\documentclass[twocolumn,superscriptaddress,showpacs,prd,aps,amsmath,amssymb,nofootinbib,floatfix]{revtex4-1}                                        
\usepackage{natbib}
\usepackage{graphicx,color}
\usepackage{xcolor}
\usepackage{amsmath,amssymb}
\usepackage{verbatim}
\usepackage{float}
\usepackage{wasysym}
\usepackage{amssymb,graphicx}
\usepackage{epsfig}
\usepackage{psfrag}
\usepackage{dsfont}
\usepackage{amsfonts}
\usepackage{mathrsfs}
\usepackage{multirow}
\usepackage{times}
\usepackage{bm}
\usepackage{hyperref}
\usepackage{scalefnt}
\usepackage{xspace}
\usepackage{physics}
\usepackage{siunitx}
\usepackage{soul}
\hypersetup{
  colorlinks=true,        
  linkcolor=blue,         
  citecolor=cyan,         
}
\usepackage{orcidlink}

\usepackage{pifont}
\usepackage[normalem]{ulem}   
\usepackage{grffile}

\graphicspath{{./images}}

\newcommand{\GG}{\gamma}

\newcommand{\GR}{\rho}

\newcommand{\be}{\begin{equation}}
\newcommand{\ee}{\end{equation}}

\newcommand{\TDD}[3]{\tilde{#1}_{#2 #3}}

\newcommand{\fD}{{\raise0.8ex\hbox{${}^{\ \scalebox{0.7}{$\circ$}}$}}\hspace{-6.6pt}D}

\newcommand{\mbh}{M_{\rm BH}}

\def\QEQ{{%
    \setbox0\hbox{$I$}%
    \rlap{\hbox to \wd0{\hss--\hss}}\box0
}}

\newcommand{\eg}{e.g.,~}

\begin{document}

\title{
Gravitational wave signatures from massive disks around spinning black holes
}

\author{Jamie Bamber} 
\affiliation{Department of Physics, University of Illinois Urbana-Champaign, Urbana, Illinois 61801, USA}

\author{Maxwell Rizzo}
\affiliation{Department of Physics, University of Illinois Urbana-Champaign, Urbana, Illinois 61801, USA}

\author{Antonios Tsokaros\orcidlink{0000-0003-2242-8924}}
\affiliation{Department of Physics, University of Illinois Urbana-Champaign, Urbana, Illinois 61801, USA}   
\affiliation{National Center for Supercomputing Applications, University of Illinois at Urbana-Champaign, Urbana, IL 61801, USA}
\affiliation{Research Center for Astronomy and Applied Mathematics, Academy of Athens, Athens 11527, Greece}

\author{Milton Ruiz\orcidlink{0000-0002-7532-4144}}
\affiliation{School of Arts and Sciences, Fuyao University of Science and Technology, Fuzhou, 350109, China}
\affiliation{Departamento de Astronom\'{\i}a y Astrof\'{\i}sica, Universitat de Val\`encia,
  Dr. Moliner 50, 46100, Burjassot (Val\`encia), Spain}

\author{Stuart L. Shapiro}
\affiliation{Department of Physics, University of Illinois Urbana-Champaign, Urbana, Illinois 61801, USA}
\affiliation{Department of Astronomy, University of Illinois Urbana-Champaign, Urbana, Illinois 61801, USA}

\date{\today}

\begin{abstract}
We present new general relativistic hydrodynamic simulations of massive self-gravitating disks around spinning black holes, with the black hole spin aligned to the disk axis. We explore the effect of disk mass and initial angular momentum profile, evolving disks with masses ranging from $\sim 1\%$ to $60\%$ of the mass of the black hole and employing two different initial disk angular momentum distributions, both of which are (in principle) unstable to the growth of the Papaloizou-Pringle instability (PPI). We demonstrate the strong dependence of the growth of the PPI on both the disk mass and initial angular momentum distribution. We find that larger disk masses can delay the growth of the $m = 1$ PPI mode, and that the growth of instabilities is highly sensitive to the initial angular momentum profile. This demonstrates that mass ratio and disk compactness alone are \textit{not sufficient} to characterize self-gravitating disks or their gravitational wave (GW) signals, as the angular momentum distribution is also of paramount importance. In addition, we show for the first time that, for more massive disks, the ellipsoidal $m = 2$ PPI mode can grow \textit{prior} to the usual $m = 1$ PPI, producing a distinct higher-frequency signature in the gravitational waveform. We explore the detectability of the GW signals for a range of black hole masses and current and future detectors, and find that DECIGO (LISA) should be able to detect systems with masses $1000 M_{\odot}$ ($10^5 M_{\odot}$) out to $\sim 9000 \mathrm{Mpc}$ $(\sim 1000 \mathrm{Mpc})$. These observatories will also be able to distinguish the signature of high-mass disks across the entire observable range. 
\end{abstract}

\maketitle

\section{Introduction}

Black holes with disks of baryonic matter are common throughout the universe. 
They can be formed from the mergers of binary neutron stars or neutron star-black hole systems \cite{Lovelace:2013vma,Paschalidis:2014qra,Ruiz:2016rai,Ruiz:2021gsv}, from the collapse of massive stars \cite{MacFadyen1999,Shibata:2002br,Shapiro:2002kk,Shapiro:2004zx,Shibata:2016vzw,Sun2017,Sun:2018gcl,Sun:2018puk,Fujibayashi:2022xsm,Lam:2026asp}, from the accumulation of gas around a supermassive black hole in active galactic nuclei \cite{LyndenBell1969,Shakura1973,Paczynski1978,Gold:2013zma}, or from galaxy or proto-galaxy mergers in the early universe \cite{Mayer:2009qr}. In the formation channel from binary mergers, more massive disks are formed when the tidal disruption occurs further from the ISCO, when the mass ratio is large, and for black holes with larger spin \cite{Foucart:2014nda,Rezzolla:2010,Lovelace:2013vma}. These accretion disks can be subject to dynamical instabilities that induce time-varying quadrupole moments, making them important sources of gravitational waves (GWs) for future observatories like LISA \cite{LISA} and DECIGO \cite{DECIGO}. Such systems are also expected to be multimessenger sources, as accretion onto the spinning black hole can power electromagnetic emission alongside the GW signal, via ultrarelativistic Blandford-Znajek jets \cite{Blandford1977,Ruiz:2026ytb} along with thermal emission (via a combination of bremsstrahlung, synchrotron, and inverse-Compton) from the disk itself \cite{Abramowicz:2011xu}.

The study of instabilities in gravitating fluid disks has a long history (see \cite{Hunter:1972,Lodato:2007hmf,Abramowicz:2011xu} and references therein).
One of the most important instabilities is the Papaloizou-Pringle instability (PPI) \cite{Papaloizou1983}. This is a global hydrodynamic instability 
which results in the growth of nonaxisymmetric density modes of the form $\rho_0 \propto e^{i(m\phi - \omega t)}$, where $\omega$ has both real and imaginary parts. This was first identified from perturbation theory in Newtonian gravity, and occurs when a wave travelling backwards with respect to the fluid at the inner edge of the disk exchanges energy and angular momentum with a wave travelling forwards with respect to the fluid at the outer edge, causing both waves to grow in amplitude \cite{Zurek1986,Goldreich1986,Blaes1987,Hawley1987,Goodman1987,Hawley91,Papaloizou1995,Goodman2001,Heinemann2012}. As such it depends on the inner and outer edges of the disk. The existence of unstable PPI modes has been shown to depend on the profile of the specific angular momentum $l = -u_{\phi}/u_t$, often parameterized as $l \propto r^{2-q}$. Unstable PPI modes exist for $q_c < q \leq 2$, where $q = 2$ corresponds to a uniform specific angular momentum and $q_c$ is a critical value which, in Newtonian gravity, has been found to be $q_c = \sqrt{3} \sim 1.732$ \cite{Papaloizou85}. In general, the growth of the instability is more efficient for values of $q$ closer to $2$ \cite{Balbus2003,Zurek1986}. A Keplerian rotation profile corresponds to $q = 3/2 < q_c$, hence a Keplerian disk is stable against the PPI. Most astrophysical disks are likely to have stable, Keplerian,  profiles. However, as discussed in, e.g. \cite{Wessel:2020hvu}, there is  evidence that PPI-unstable BH-disk systems can form in certain scenarios. For example, simulations of the gravitational collapse of rapidly rotating massive stars in \cite{Uchida:2017qwn} showed the formation of a disk with a near-constant specific angular momentum profile in the main body of the disk, indicating it will be unstable to the PPI.  
 
While the self-gravity of black hole accretion disks has often been neglected, in nature some black holes may be immersed in disks whose local gas reservoir is comparable to or larger than their own mass. Particularly, stellar-mass black holes embedded in self-gravitating AGN disks where gas densities are high enough for the circumbinary disk to be comparable in mass to the black hole itself~\cite{Stone:2016wzz,Tagawa:2021swz}.

The end result of the PPI when the instability saturates is a persistent nonaxisymmetric configuration of orbiting lumps. Numerical relativity simulations, using axisymmetric equilibrium initial data, have been conducted for such PPI-unstable $q = 2$ self-gravitating disks around both nonspinning \cite{Korobkin2011,Kiuchi:2011re} and spinning \cite{Wessel:2020hvu,Tsokaros_2022a,Ruiz:2026ytb} BHs, demonstrating the production of GWs. In addition, further works have explored the effect of a magnetic field and the magnetorotational instability (MRI) \cite{Balbus1991} in relation to the PPI \cite{Bugli2018,Wessel:2023jng,Ruiz:2026ytb}, along with the effect of the alignment of the black hole's spin with the rotation axis of the disk \cite{Tsokaros_2022a,Ruiz:2026ytb}.

These studies typically considered disks of at most $\sim 10\%$ of the mass of the black hole. What about disks of even larger mass? Such disks have mostly been treated as assumed initial data, motivated by the collapse of rapidly rotating massive stars~\cite{Shibata:2021sau}, with previous direct-collapse simulations suggesting disk fractions closer to $\sim 10\%$~\cite{Sun2017,Shapiro:2002kk,Shapiro:2004zx,Shibata:2002br,Sun:2018puk}; however, a recent numerical study has shown the possible formation of disks of mass ratio up to $M_{\mathrm{disk}}/M_{\mathrm{BH}} \sim 1$ \cite{Lam:2026asp}. Whether larger-mass disks can form in nature, and how their dynamics and GW emission differ remain open questions. As GW signals from a disk scale with its mass, all else being equal, such very massive self-gravitating disks may be the most important BH-disk sources for GW observatories.

Newtonian studies \cite{Goldreich1986,Goodman1987,  Goodman1988,Christodoulou1992,Christodoulou1993} have explored the effect of increasing self-gravity on the stability of massive disks via both an analysis of the linearized equations and the dynamical evolution of idealized two-dimensional systems. They find that sufficiently large self-gravity can stabilize, and thus suppress, the PPI (also referred to as the ``P mode") \cite{Christodoulou1993}, with highly self-gravitating extended disks instead being dominated by ``edge mode" instabilities, with corotations inside and close to the edges of the disk. Do the same results apply for very massive self-gravitating disks around black holes in general relativity?

Some numerical relativity studies have started to explore the parameter space of more massive disks. With regard to the general relativistic hydrodynamics, this can be parameterized by the choice of disk mass, the specific angular momentum profile, and the disk compactness. In \cite{Shibata:2021sau} the authors consider the formation of a $50M_{\odot}$ black hole with a massive disk from the collapse of a rapidly rotating very massive star. They evolve a series of self-gravitating disks with mass ratios ranging from $M_0/M_{\mathrm{BH}} = 30\%$ to $100\%$, with an initial angular momentum distribution given by $j = h u_{\phi} = \Omega^{-n}$ where $j$ is an alternative measure of the specific angular momentum, $h$ is the specific enthalpy, $n = 1/7$ and $\Omega = u^{\phi}/u^t$ is the angular velocity. In the Newtonian limit this corresponds to approximately $q \sim 2/(1+n) \sim 1.75$. They use the DD2 equation of state, and choose fairly compact disks with the outer radius $r_{\mathrm{out}}$ at most $\sim 50$ times the black hole gravitational radius $G M_{\mathrm{BH}}/c^2$. These choices are motivated by the formation scenario of collapse from a rapidly rotating massive stellar core \cite{Uchida:2018ago,Sun2017,Shibata:2002br,Sun:2018puk}.

For this range of parameters, they find that all their disks are unstable to the growth of the $m=1$ PPI, with the growth of higher-order $m$ modes occurring later and being generated by the $m=1$ PPI spiral arm. They find that both increasing the disk compactness ($M_{\mathrm{BH}}/r_{\mathrm{out}}$) for a given mass ratio $M_0/M_{\mathrm{BH}}$, and increasing the mass ratio for a given compactness, cause the growth timescale for the PPI to \textit{decrease}. They also find that more massive disks, for a given compactness, give a larger maximum relative amplitude of the $m = 1$ density mode. The GW signals are categorized into three regimes depending on the disk mass and compactness, and the authors argue that such signals could provide an alternative explanation for GW190521 \cite{LIGOScientific:2020iuh}. 

However, there remains a large amount of parameter space to explore, and there are other astrophysical scenarios where less-compact disks are more likely. One example is the formation of supermassive disks surrounding massive black holes of $10^4 - 10^6 M_{\odot}$. Such disks may form from either the collapse of a rapidly rotating gas halo \cite{Latif:2014bwa}, in which angular momentum conservation produces a self-gravitating disk around a growing central object, or from the merger of gas-rich galaxies, where strong inflows drive the formation of a self-gravitating disk around a supermassive star \cite{Zwick:2025eik} which may subsequently collapse to form a black hole. Because self-gravity is dynamically important in these disks and they extend over hundreds of AU, they are expected to be both massive and considerably less compact than the disks considered in collapse scenarios for stellar-mass black holes, making them a natural target for the massive, extended regime explored here. The latter scenario has gathered particular attention in recent years, as different types of optically thick self-gravitating disks around accreting compact objects have been proposed \cite{Chen:2026ztw,Zwick:2025eik} as possible explanations for the compact, high-redshift sources known as ``Little Red Dots" \cite{Matthee:2023utn} observed by the James Webb Space Telescope.

Another important consideration is the specific angular momentum profile, parameterized by $q$. Astrophysical disks, if they are not purely Keplerian, may obtain a variety of angular momentum profiles, and, as discussed earlier, Newtonian studies indicate this will have a large impact on the formation of instabilities and the subsequent GWs. In this work we continue our series of investigations \cite{Tsokaros2018a,Wessel:2020hvu,Tsokaros_2022a,Wessel:2023jng,Ruiz:2026ytb} by evolving a set of massive, idealized, self-gravitating extended disks, with $r_{\mathrm{out}}/M_{\mathrm{BH}} \gtrsim 100$ for our most massive cases. We explore the impact of two parameters, the ratio of the mass of the disk to the black hole mass $M_0/M_\mathrm{BH}$, and $q$, the parameter for the specific angular momentum profile, on the growth of the PPI and other unstable modes and the GWs produced. 

We find that both the $q$ parameter and the mass ratio $M_0/M_\mathrm{BH}$ have a large effect on both the development of the PPI and the GWs produced. The $q = 1.85$ cases show a much smaller growth rate for the PPI, such that it failed to develop significantly or saturate by the end of the simulations at $\sim 30$ orbital periods. This demonstrates that disk mass and disk compactness alone are not sufficient to characterize the parameter space, dynamics, or GW emission. While the cases with $q = 1.99$ do exhibit the growth and saturation of the $m = 1$ PPI mode, including the formation of the characteristic ``blob" or ``planet" overdensity and corresponding GW signals, the growth rate decreases with increasing disk mass. Furthermore, unlike in previous works, we observe an $m = 2$ ellipsoidal mode, which we identify as the $m = 2$ PPI mode, growing \textit{before} the $m = 1$ PPI. Its growth does not appear to be suppressed by increasing the disk mass, which may be due to its corotation radius lying inside the radius of maximum density, closer to the black hole. The $m = 2$ mode in turn produces a distinctive high-frequency part of the GW signal, which may allow future GW observatories to constrain the properties of unstable disks. Although these disk sequences are less compact than some evolved in previous works, and consequently produce smaller amplitude GW signals, the emission is still sufficiently strong that future GW detectors should be able to observe it out to astrophysically relevant distances. Cosmic Explorer will be able to detect a disk with mass ratio $M_{0}/M_{\mathrm{BH}} \sim 60\%$ around a $\sim 50 M_{\odot}$ BH out to $\sim 80 \mathrm{Mpc}$, enough to cover the entire Virgo galactic supercluster, while DECIGO could detect a $\sim 10^3 M_{\odot}$ system out to $\sim 9 \mathrm{Gpc}$ or redshift $z \sim 1$. While we do not include magnetic fields in this work, past studies \cite{Ruiz:2026ytb} indicate such disks can support powerful Blandford-Znajek jets, and from the black hole accretion rate we estimate our present disks could support bolometric luminosities of up to $\sim 10^{52}\mathrm{erg} \mathrm{s}^{-1}$ \cite{shapiro17}, making them compelling multimessenger sources.

The remainder of the paper is structured as follows: in Sec. \ref{sec:methods} we describe our methods, including our initial data construction, evolution code, and diagnostics. In Sec. \ref{sec:Results} we present our results, first describing the dynamical evolution of the disks and analyzing the resulting instabilities, then examining the GW signals, relating them to the unstable modes. We also scale our signals for different hypothetical sources, and analyze their detectability with current and future GW observatories. Finally, we estimate the possible electromagnetic emission, then discuss our findings and conclude in Sec. \ref{sec:discussion}. Unless otherwise stated, all quantities are expressed in geometric units with $G = c = 1$.

\section{Methods}
\label{sec:methods}

Our numerical methods are largely the same as those adopted in our previous works \cite{Tsokaros2018a,Tsokaros_2022a,Wessel:2023jng,Ruiz:2026ytb}.

\subsection{Initial data}

\begin{figure}[tbp]
\begin{center}
\includegraphics[width=0.99\columnwidth]{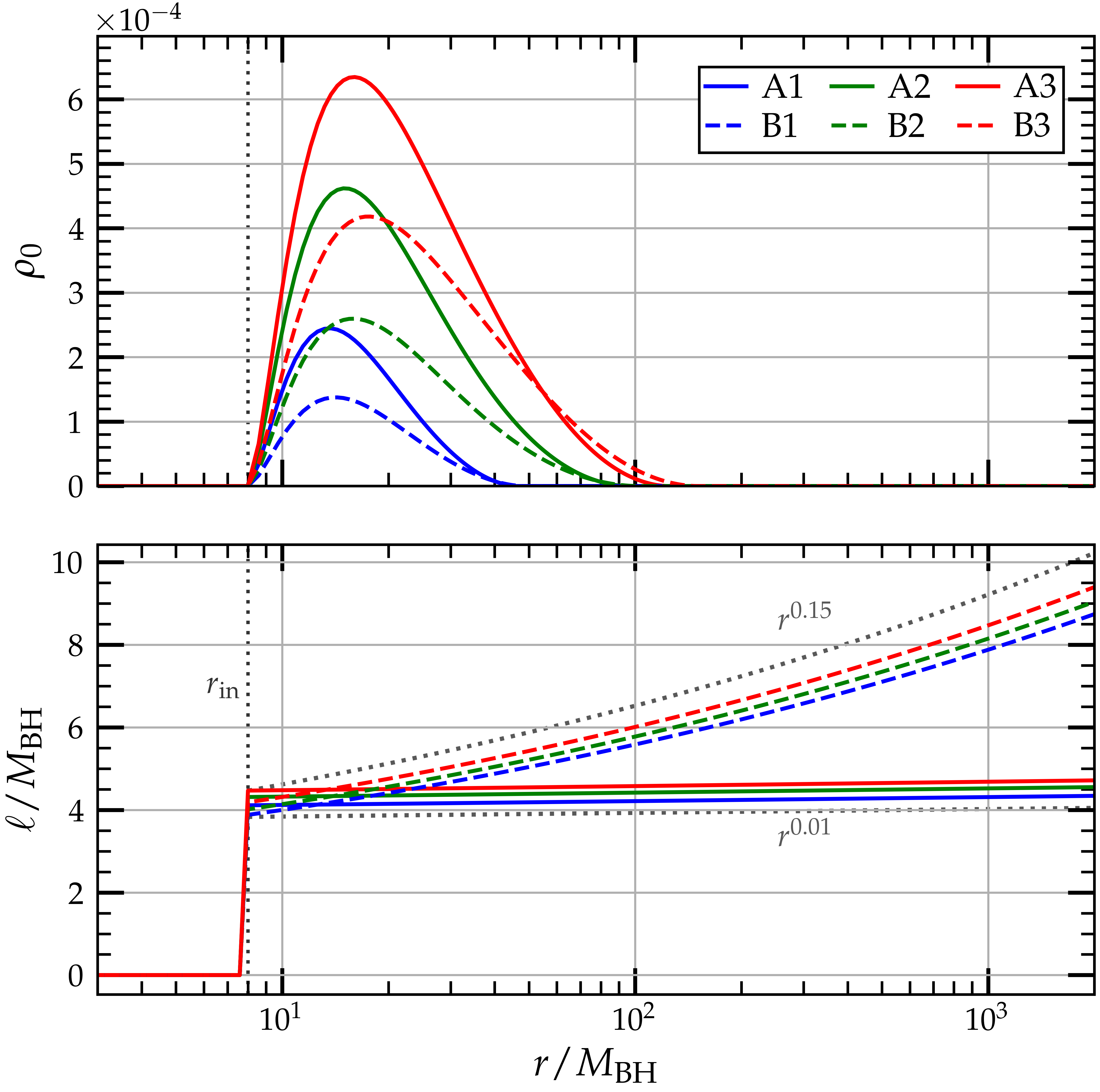}
\caption{Initial rest-mass density $\rho_0$ and specific angular momentum $\ell = -u_{\phi}/u_t$ along the $x$ axis vs $r/M_{\rm BH}$. All disks have $r_{\rm in}/M_{\rm BH} = 8$, and $\ell=0$ inside $r_{\rm in}$.}
\label{fig:emden_ell}
\end{center}
\end{figure}

The initial data are constructed using the COCAL code \cite{Tsokaros2018a} and closely match the setup used in \cite{Tsokaros_2022a}. It employs a new waveless formulation in Kerr-Schild coordinates. In this formulation elliptic pieces of the full Einstein equations are solved by decomposing the conformal 3-metric, $\TDD{\GG}{i}{j}:=f_{ij}+h_{ij}$, where $f_{ij}$ is the flat Minkowski metric and the $h_{ij}$ are non-flat contributions that survive at large distances. The conformal factor relates the conformal and full 3-metric, $\GG_{ij} = \psi^4 \TDD{\GG}{i}{j} $. An additional gauge assumption, ${\rm det}(\TDD{\GG}{i}{j})={\rm det}(f_{ij})$, pushes all changes in the volume element into the conformal factor $\psi$ and removes the additional degree of freedom. A spherical region inside the black hole horizon is excised from the domain during the elliptic solve to avoid the singularity and is then smoothly filled with a polynomial fit in all evolution variables. 

The fluid variables are determined alongside the spacetime variables through a coupled iterative procedure (see \cite{Tsokaros2018a}). As in our previous works, we use an ideal-gas $\Gamma$-law equation of state (EOS), $P =(\Gamma - 1)\rho_0 \epsilon$, which reduces to a polytropic EOS under constant entropy, $P = K\rho_0^\Gamma$. Our system is therefore scale-free: the black holes could, in principle, correspond to stellar-origin or supermassive black holes, and in Sec. \ref{sec:GWs} we rescale our results to different physical black hole masses for various hypothetical astrophysical sources. 

The initial parameters for our seven cases are shown in Table \ref{tab:id}. The first case, designated ``ML" for ``(near) massless", is a canonical reference case with a negligible disk mass, $q = 2$, and $\Gamma = 4/3$, appropriate for radiation pressure domination, and chosen to match the setup of~\cite{Wessel:2020hvu,Tsokaros_2022a} and thereby provide a direct connection to our previous results. Massive disks around stellar-mass BHs are unlikely to be radiation dominated everywhere, for which $\Gamma = 4/3$, but this adiabatic index serves here as a well-studied numerical benchmark for our canonical ML case.

For our other six cases we use $\Gamma = 1.6$, which provides an approximate description for a hot, gas-pressure-supported disk somewhat below the non-relativistic value of $\Gamma = 5/3$ \cite{Gammie:2025hwm}, and gives disks of the desired mass and compactness range. While this does not perfectly model the detailed radiation-hydrodynamics of, for example, self-gravitating disks in Little Red Dots, it provides a good starting point to explore the fully relativistic, self-gravitating dynamics and the development of instabilities. 

The ``A" cases use $q = 1.99$, close to the maximally unstable value, while the ``B" cases use $q = 1.85$, smaller but still in the unstable regime as predicted from Newtonian and linearized theory. The ratio of disk rest mass to black hole mass increases with case number from $M_0/M_{\mathrm{BH}} \sim 1\%$ for A1/B1, $M_0/M_{\mathrm{BH}} \sim 10\%$ for A2/B2, and $M_0/M_{\mathrm{BH}} \sim 60\%$ for A3/B3.  All cases have the inner radius of the disk set to $r_{\mathrm{in}}/M_{\mathrm{BH}} = 8.0$, and black holes with a dimensionless spin of $\chi = 0.8$ aligned with the rotation axis of the disk. To construct each of our $A$ and $B$ sequences we keep the inner radius $r_{\mathrm{in}}$ and the EOS polytropic constant and adiabatic index ($K$, $\Gamma$) fixed. The rotation law is fixed within the respective A/B sequences, however the specific angular momentum at the inner disk edge, $\ell_{\rm in}$, increases mildly with case number due to increasing self-gravity within the more massive disks. The outer radii of the disk range from $r_{\mathrm{out}}/M_{\mathrm{BH}} = 31 $ for the ML case to $124$ and $150$ for the A3 and B3 cases, respectively. Slices along the $x$ axis of the rest-mass density $\rho_0$ and the specific angular momentum $l = -u_\phi/u_t$ are shown in Fig. \ref{fig:emden_ell}.  

\begin{table*}[t]
\centering
\setlength{\tabcolsep}{4pt}
\caption{The initial BH-disk models. The angular momentum of the disks and BHs are aligned along the $z$ axis, with dimensionless BH spins of $0.8$. Columns are the model name, the exponent $q$ of the angular velocity power law, the adiabatic index $\Gamma$ of the EOS, the rotational period at the radius of maximum density, $P_c$, the inner specific angular momentum, $\ell_{\rm in}$, the inner edge of the disk, $r_{\rm in}$, the maximum density coordinate, $r_c$, the outer edge of the disk, $r_{\rm out}$, the rest
mass of the disk, $M_0$, the
ADM mass, $M$, the approximate dynamical timescale, $t_d = 1/\sqrt{\GR_{\rm max}}$, and the initial ratio of disk rotational kinetic energy, $T$, to disk gravitational binding energy, $W$.
Here $\mbh$ is the mass of the BH.}
\label{tab:id}
\begin{tabular}{ccccccccclcc}
\hline\hline
Model
& $q$
& $\Gamma$
& $P_c/\mbh$
& $\ell_{\rm in}/\mbh$
& $r_{\rm in}/\mbh$
& $r_c/\mbh$
& $r_{\rm out}/\mbh$
& $M_0/\mbh$
& $M/\mbh$
& $t_d/\mbh$ 
& $\vert T/W \vert$ \\
\hline\hline
\noalign{\vskip 0.05cm}
ML & 2.00 & $4/3$ & 284.9 & 4.000 & 8.00 & 12.5 & 31.0 & $1.8\times10^{-7}$ & 0.98 & $1.77\times10^{5}$ & $3.7\times10^{-7}$ \\ \hline
A1 & 1.99 & 1.6 & 325.8 & 4.112 & 8.00 & 13.8 & 46.5 & $1.87\times10^{-2}$ & 1.00 & $1.28\times10^{3}$ & $0.02$ \\ \hline
A2 & 1.99 & 1.6 & 367.1 & 4.313 & 8.00 & 14.9 & 95.4 & $1.98\times10^{-1}$ & 1.18 & $9.31\times10^{2}$ & $0.11$ \\ \hline
A3 & 1.99 & 1.6 & 419.0 & 4.468 & 8.00 & 16.1 & 124 & $6.02\times10^{-1}$ & 1.59 & $7.94\times10^{2}$ & $0.20$ \\ \hline
B1 & 1.85 & 1.6 & 345.5 & 3.880 & 8.00 & 14.3 & 48.8 & $1.07\times10^{-2}$ & 0.99 & $1.71\times10^{3}$ & $0.01$ \\ \hline
B2 & 1.85 & 1.6 & 411.2 & 4.016 & 8.00 & 16.1 & 101 & $1.21\times10^{-1}$ & 1.10 & $1.24\times10^{3}$ & $0.07$ \\ \hline
B3 & 1.85 & 1.6 & 487.9 & 4.185 & 8.00 & 17.8 & 150 & $6.65\times10^{-1}$ & 1.65 & $9.78\times10^{2}$ & $0.22$ \\ \hline
\end{tabular}
\end{table*}

\begin{table*}[t]
\centering
\caption{Grid parameters used for the evolution of the BHDs of Table
\ref{tab:id}. The computational grid consists of a set of 13 nested refinement
boxes centered on the BH apparent horizon. The grid spacing on the coarsest
level is $\Delta x_{\rm max}=50\mbh$, while in the finest refinement level it is
$\Delta x_{\rm min} \approx 0.0122\mbh$. Note that the ADM mass $M$ ranges from $\approx 0.98$--$1.65\mbh$
depending on the model.
}
\label{tab:evol}
\label{tab:grids}
\begin{tabular}{ccc}
\hline\hline
$\{x,y,z\}_{\rm min}$ & $\{x,y,z\}_{\rm max}$ &
Grid hierarchy (Box half-length) \\  %
\hline
$-4000\mbh$ & $4000\mbh$ &
\shortstack[l]{$\{ 0.5,\; 1.56,\; 3.12,\; 6.24,\; 12.48,\; 25,\; 50,$\\
$\phantom{\{} 100,\; 200,\; 399,\; 799,\; 1597,\; 4000 \}\mbh$} \\
\hline\hline
\end{tabular}
\end{table*}


\subsection{Evolution}

We evolve all the cases in full general relativity using the well-tested standalone \textsc{Illinois GRMHD} code \cite{Etienne:2010ui,Etienne:2011re,Farris:2012ux} and the same methods as in our previous works (see \eg \cite{Wessel:2020hvu,Tsokaros_2022a,Ruiz:2026ytb}). For the spacetime evolution we use the Baumgarte–Shapiro–Shibata–Nakamura (BSSN) formulation of the Einstein equations \cite{Shibata95,BS} with the moving-puncture gauge condition (Eqs. (2)-(4) in \cite{Etienne:2007jg}). We set the damping parameter $\eta$ in the shift evolution equation to $\eta = 26.63$, approximately $\eta = 1.375/M$ for our lower mass disks, where $M$ is the Arnowitt-Deser-Misner (ADM) mass, following \cite{Khan:2018ejm}. Note that $M/M_{\mathrm{BH}}$ ranges from $\sim 1$ to $1.65$ for the cases we consider here. 

The numerical grids are a set of properly nested cubes, using 13 refinement levels from $n = 0,1,\dots, 12$ with the side lengths specified in Table \ref{tab:grids}. The grid spacing on the coarsest level is $\Delta x = 50 M_{\mathrm{BH}}$, while on the finest level it is $\Delta x = (50/2^{12}) M_{\mathrm{BH}} = 0.0122 M_{\mathrm{BH}}$. Note that while the equatorial radius of the black holes starts at the Kerr-Schild horizon value, $r_{\mathrm{BH}} = r_+ = M_{\mathrm{BH}}(1 + \sqrt{1 - \chi^2}) = 1.60 M_{\mathrm{BH}}$ for $\chi = 0.8$ where $\chi$ is the dimensionless spin of the black hole, under the action of the moving puncture gauge conditions in the first $\sim 20 M$ of evolution, the coordinate size of the apparent horizon shrinks to a late-time value of $\sim 0.2$ to $\sim 0.25$ times $r_+$, close to the value for quasi-isotropic coordinates described in \cite{Liu:2009al}. Hence we need an additional refinement level to ensure that, after the coordinates have settled down, we retain sufficient resolution of between 50 and 60 grid points across the horizon. At the boundaries we apply outgoing-wave (Sommerfeld) boundary conditions to all the BSSN variables. 

Here we use sixth-order centred spatial derivative stencils, except for shift advection terms where sixth-order upwind stencils are used, along with seventh-order Kreiss-Oliger dissipation \cite{Baker:2006yw}. 

Time integration is performed using the Method of Lines with a fourth-order Runge-Kutta integration scheme with a Courant-Friedrichs-Lewy (CFL) factor set to 0.36048 on levels 5 to 12 and 0.02253 on the coarsest level, with time refinement factors $\Delta t_{0}/\Delta t = \{1,1,1,1,1,2,4,8,16,32,64,128,256\}$ where $\Delta t_{0}$ is the timestep on the coarsest level. This is to ensure we satisfy the stability condition $\eta < 1.5/\Delta t_{0}$~\cite{Etienne:2011re}. The general relativistic hydrodynamics equations for the fluid of the disks are evolved in conservative form with the high-resolution shock-capturing method (see Eqs. (27)-(29) in \cite{Etienne:2010ui}) which employs a modified piecewise parabolic reconstruction scheme (PPM+) \cite{Colella84,Duez:2005sf} and the Harten, Lax, and van Leer (HLL) approximate Riemann solver \cite{Harten83}. Here we are considering non-magnetized disks, so we do not need to evolve the magnetic field. 

As in \cite{Tsokaros_2022a} we also modify the equation of motion for the conformal factor $\phi$ by adding a damping term which damps the Hamiltonian constraint violations (see Eq. (19) in \cite{DMSB}) with the damping coefficient set to $c_{\mathrm{H}} = 0.08$ \cite{Raithel2022}.

\subsection{Diagnostics}

From the Newtonian theory \cite{Papaloizou84,Papaloizou85,Goodman1988,Christodoulou1992,Christodoulou1993} and previous simulations \cite{Wessel:2020hvu,Tsokaros_2022a,Ruiz:2026ytb} we expect the dominant unstable mode to be the $m = 1$ one-spiral-arm PPI, followed by other low-$m$ modes like $m = 2$. Hence, following \cite{Paschalidis:2015mla,Yang:2018bzx,Espino:2019ebx,Tsokaros_2022a}, we compute the time-dependent integral 
\begin{equation}
    \label{eq:Cmode}
    C_m(t) = \int_{r > r_{\mathrm{AH}}} \sqrt{-g} u^0 \rho_0 e^{i m \phi}\; \text{d}^3 x,
\end{equation}
for different $m$ modes over time, which provides a measure of the amplitude of nonaxisymmetric rest-mass density modes. Here $u^0$ is the time component of the 4-velocity, $g$ is the determinant of the spacetime metric, $\rho_0$ is the rest-mass density and $\phi$ the azimuthal angle with respect to the axis of the disk. The $r > r_{\mathrm{AH}}$ denotes that we exclude the apparent horizon of the black hole from the integral. The relative mode amplitude is given by $C_m / C_0$ where $C_0 = M_0$ is the rest mass of the disk. We also compute the pattern speed for each mode as \cite{Williams1987,Woodward1994} 
\begin{equation}
    \Omega_{p,m} = \frac{1}{m} \dv{\phi_m}{t},
\end{equation}
where the phase angle $\phi_m$ is defined as 
\begin{equation}
    \phi_m := \tan^{-1}\left(\frac{\mathrm{Im}(C_m)}{\mathrm{Re}(C_m)}\right). \label{phase_angle}
\end{equation}
The radius-dependent phase angle $\phi_m(r)$ is obtained by applying Eq. \eqref{phase_angle} to the radius-dependent density mode
\begin{equation}
    C_m(r,t) = \oint \sqrt{-g} u^0 \rho_0 e^{im \phi} r \dd \phi,
\end{equation}
evaluated on a circle at a particular coordinate radius in the equatorial plane. The corotation radius $r_{\mathrm{cr}}$ is defined as the radius at which $\Omega_{p,m} = \Omega$, where $\Omega$ is the angular velocity of the fluid. 

We extract the GWs produced by computing the $\Psi_4$ Weyl scalar using a version of the \texttt{Psikadelia} Cactus thorn \cite{PsiKadelia}, then decompose it into $s = -2$ spin-weighted spherical harmonic modes, extracted over nine spherical surfaces with radii ranging from $500 M_{\mathrm{BH}}$ to $3400 M_{\mathrm{BH}}$. To obtain the Weyl scalars one needs to choose a suitable null tetrad formed from two real spacetime vectors $l^a, n^a$ and a complex vector $m^a$ and its complex conjugate $\bar{m}^a$. \texttt{Psikadelia} constructs these via 
\begin{align}
    l^a =& \frac{1}{\sqrt{2}}(\hat{n}^{a} - \hat{v}^a_{(1)}), \\
    n^a =& \frac{1}{\sqrt{2}}(\hat{n}^{a} + \hat{v}^a_{(1)}), \\
    m^a =& \frac{1}{\sqrt{2}}(\hat{v}_{(2)}^{a} - i\hat{v}^a_{(3)}),
\end{align}
where $\hat{n}^{a}$ is the unit normal to the spatial hypersurface, satisfying $\hat{n}^{a} \hat{n}_{a} = -1$, and $\hat{v}^a_{(i)}$ are spatial orthonormal vectors satisfying $\hat{v}^a_{(i)}\hat{n}_{a} = 0$ and $\hat{v}^a_{(i)} \hat{v}_{a\;(j)} = \delta_{ij}$. The remaining degrees of freedom are $\hat{v}^a_{(1)}$ and the component of $\hat{v}^a_{(2)}$ orthogonal to $\hat{v}^a_{(1)}$ \cite{PsiKadelia}. We adopted the typical choice
\begin{align}
    \hat{v}^a_{(1)} = & \;\hat{r}^a, \\
    \hat{v}^a_{(2)} = & \;\hat{\phi}^a. \\
\end{align}

\begin{figure*}[tbp] 
    \centering
    \includegraphics[width=\textwidth]{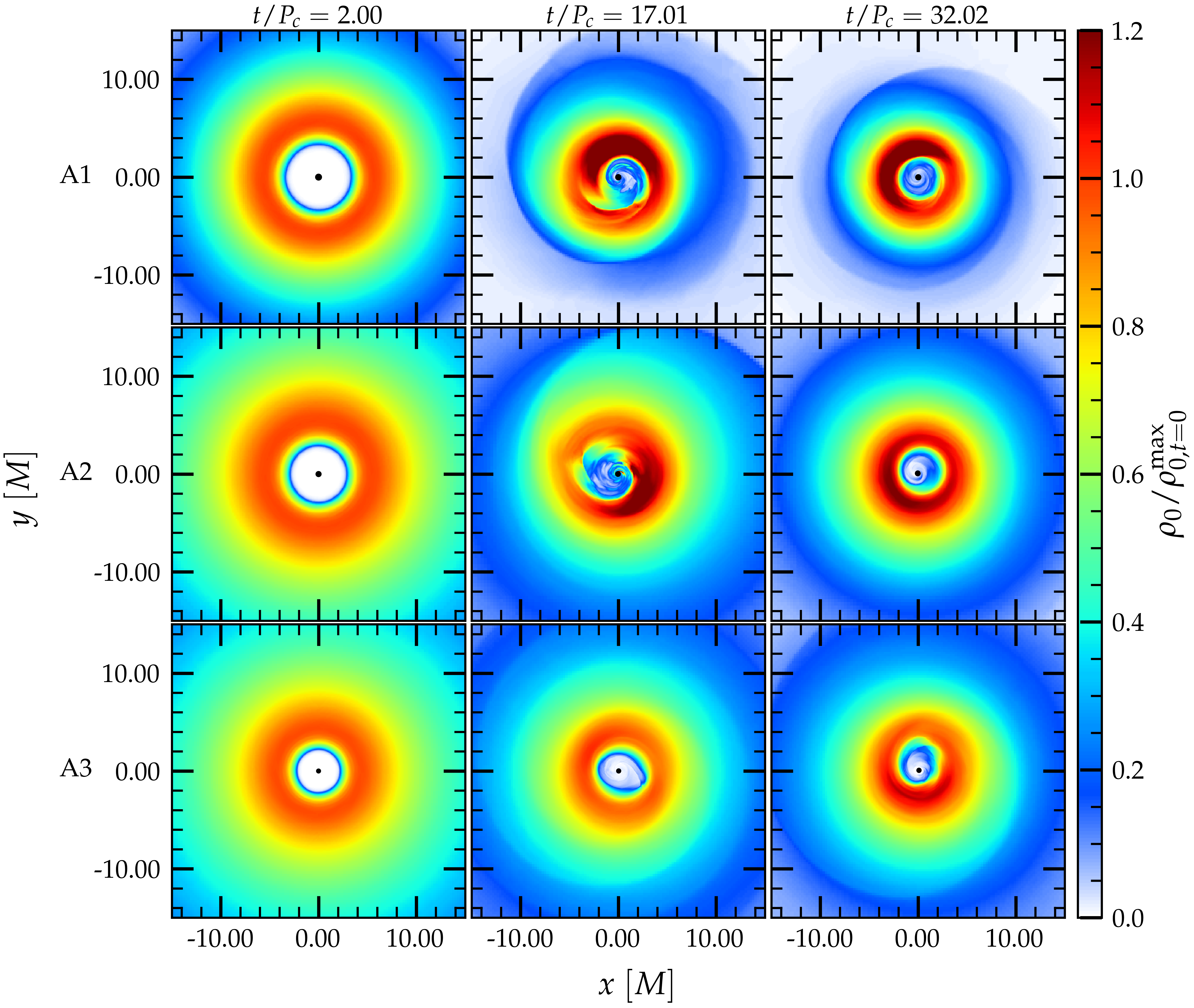}
    \caption{Pseudocolor plots of the rest-mass density, normalized by the maximum rest-mass density at $t = 0$, on the equatorial plane of the disks for the A cases with $q = 1.99$, shown at select times in the evolution. The times are normalized by $P_c$, the initial period of rotation at the radius of maximum density. We show images near the start of the simulation, after the gauge evolution has settled down (left column), around halfway through our evolutions (middle column), and near the end point of our simulations (right column).}
    \label{fig:PanelA}
\end{figure*}

\begin{figure*}[tbp]
    \centering
    \includegraphics[width=\textwidth]{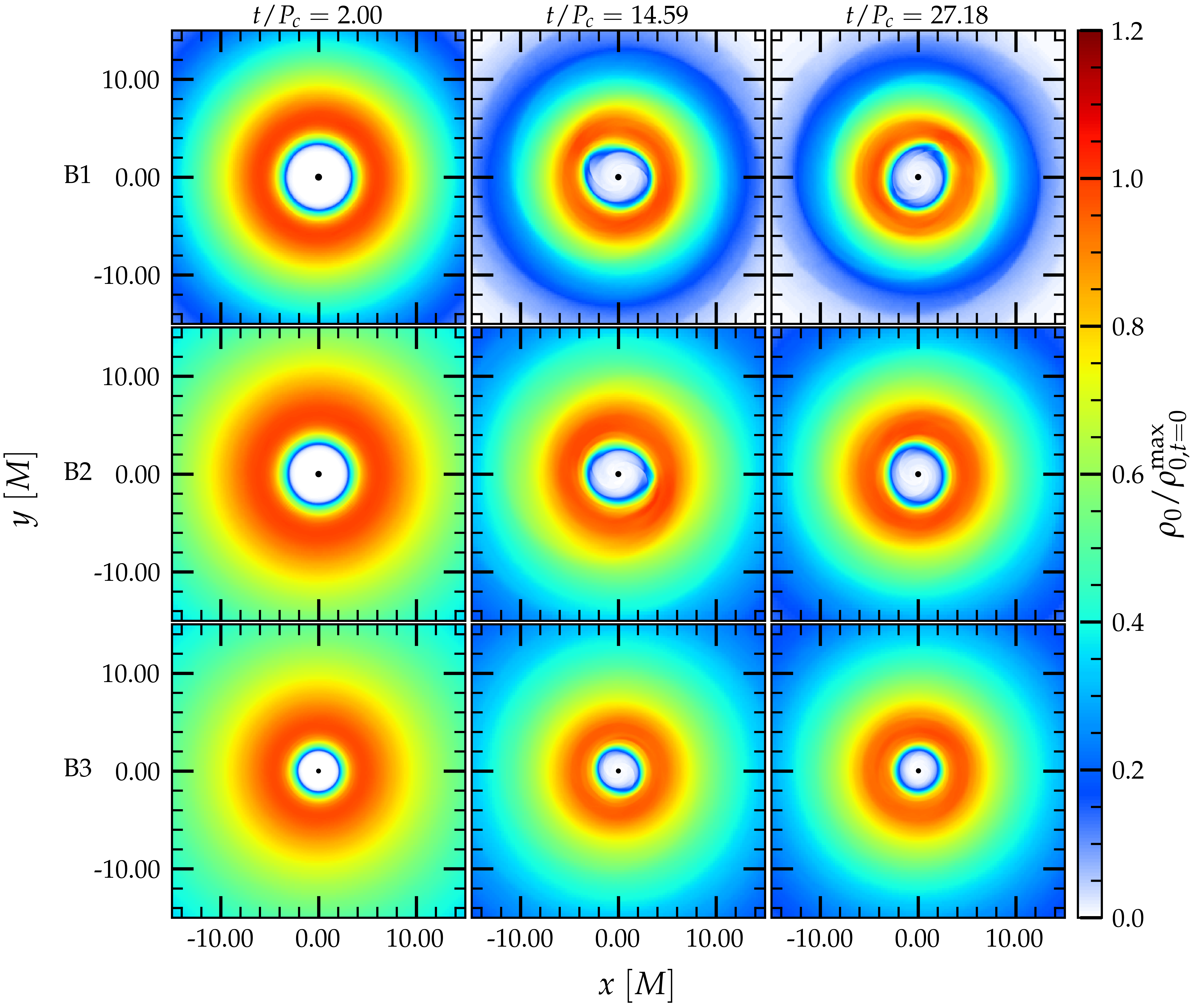}
    \caption{Same as Fig. \ref{fig:PanelA} but for the B cases with $q = 1.85$.}
    \label{fig:PanelB}
\end{figure*}

We convert from the $\Psi_4$ to the $h_+,h_{\times}$ strain via the well-tested Fourier transform method of \cite{Reisswig:2011}.  

As in our previous works we use the \textsc{AHFinderDirect} thorn \cite{ahfinderdirect} to locate the apparent horizon of the black hole and the isolated horizon formalism \cite{Dreyer-etal-2002-isolated-horizons} to measure its mass and spin. 

\section{Results}
\label{sec:Results}

\subsection{Dynamical evolution}

\label{sec:dynamics}

\begin{figure}[h] 
\begin{center}
\includegraphics[width=0.99\columnwidth]{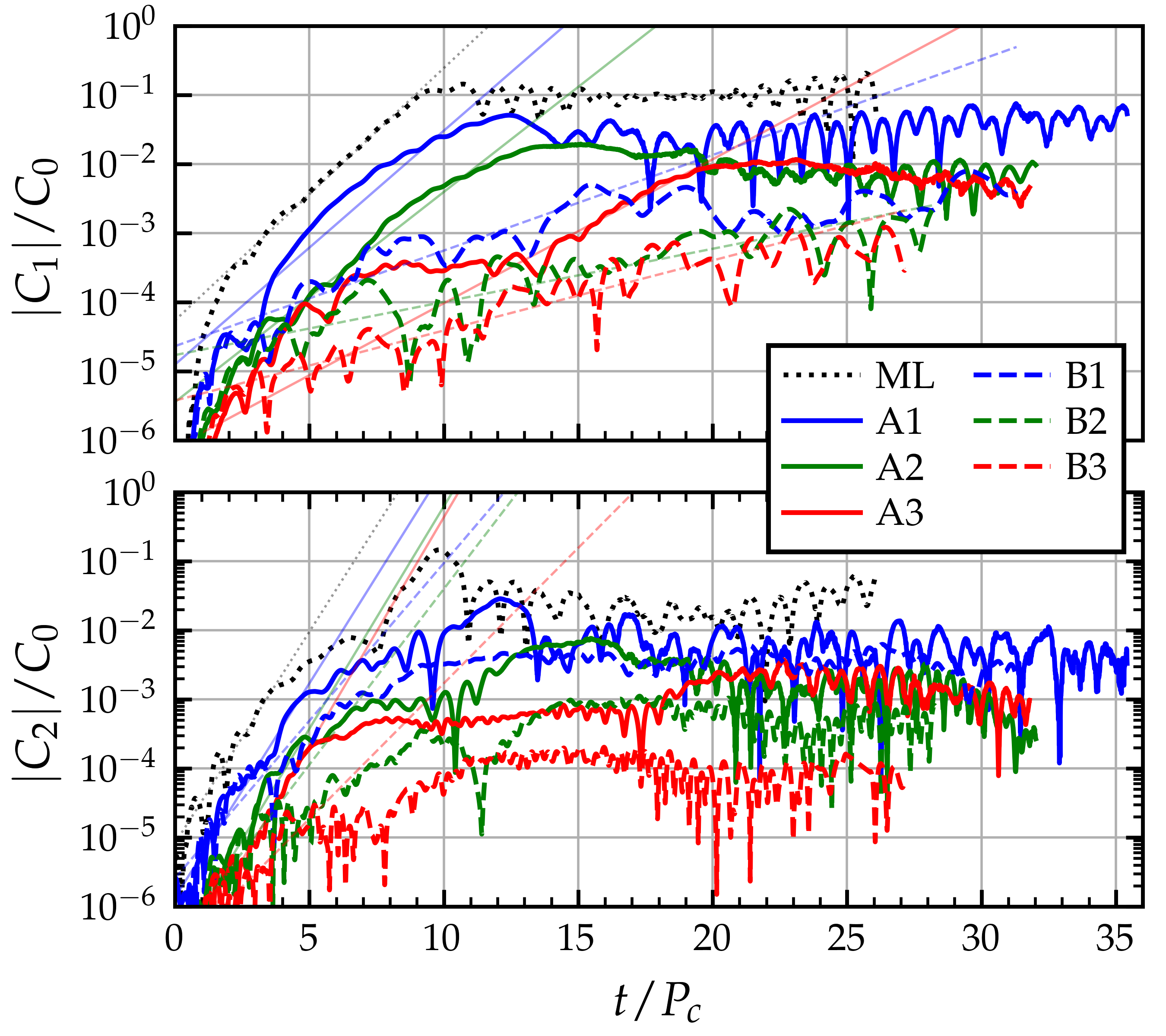}
\caption{Growth of the $m=1$ (top panel) and the $m=2$ (bottom panel) modes.}
\label{fig:modes}
\end{center}
\end{figure}

Snapshots of the rest-mass density on the equatorial plane near the start, middle, and end of our simulations are shown in Figs. \ref{fig:PanelA} and \ref{fig:PanelB} for the A and B cases, respectively. In general, we see that all three A cases with $q = 1.99$ show clear growth of the $m = 1$ PPI unstable mode, developing the characteristic one-spiral-arm structure and the ``planet" overdense lump. This can also be seen in Fig. \ref{fig:modes} where we plot the ratio of the $C_1$ and $C_2$ density modes to $C_0$ vs time, including the ML reference case. The ML and A cases (black dotted line and colored solid lines) all show a growth in the $\vert C_1 \vert/C_0$ ratio until it reaches a plateau at values between $\vert C_1 \vert/C_0 \sim 10^{-2} $ and $10^{-1}$, corresponding to the saturation of the instability. This behavior matches what has been seen in previous works for the growth and saturation of the $m = 1$ PPI (e.g. \cite{Tsokaros_2022a,Wessel:2020hvu}).

\begin{figure}[h] 
\begin{center}
\includegraphics[width=0.99\columnwidth]{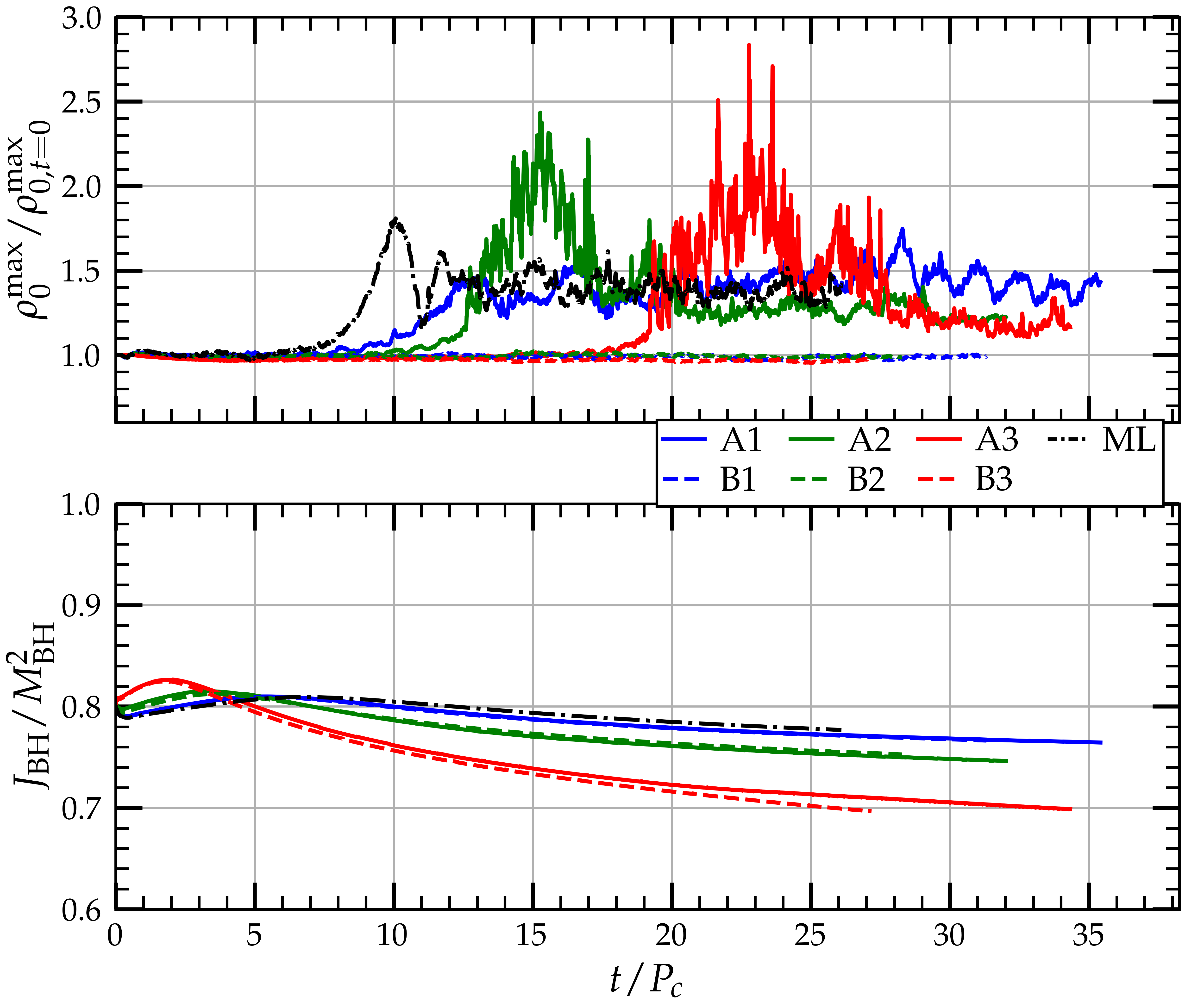}
\caption{Evolution of the maximum rest-mass density, normalized by its value at $t = 0$, and the dimensionless black hole spin $\chi = J_{\mathrm{BH}}/M_{\mathrm{BH}}^2$.}
\label{fig:maxrho}
\end{center}
\end{figure}

There is a clear dependence on the ratio of the disk to black hole mass $M_0/M_{\mathrm{BH}}$, with the near-massless ML case with $M_0/M_{\mathrm{BH}} \sim 10^{-7}$ showing the fastest PPI growth, the shortest time to reach saturation ($\sim 10 P_c$, where $P_c$ is the initial rotation period at the radius of maximum density) and the highest $C_1/C_0$ ratio of $\sim 10^{-1}$. The A3 case with $M_0/M_{\mathrm{BH}} \sim 0.6$ shows the slowest growth, the longest time to reach saturation ($\sim 20 P_c$) and a final $C_1/C_0$ ratio of $\sim 10^{-2}$. This can also be seen in the top panel of Fig. \ref{fig:maxrho}, where we show the maximum rest-mass density divided by its value at $t = 0$. One can clearly see that the ML and A cases show a substantial increase in $\rho^{\mathrm{max}}_0$ associated with the formation and saturation of the $m = 1$ PPI. After the initial saturation, when growth due to the PPI turns off, the maximum density gradually decreases as matter is accreted and the disk relaxes to a quasi-equilibrium configuration (a similar behavior was reported in previous works \eg \cite{Wessel:2020hvu,Tsokaros_2022a}). Notably, the A2 and A3 cases, with more massive disks, show a larger relative increase in $\rho^{\mathrm{max}}_0$, up to more than twice the initial value, compared to the ML and A1 cases, even though the larger mass disks have smaller $C_1/C_0$ ratios. This is because the latter is normalized by $C_0$, the total rest mass of the disk, so the A2 and A3 cases can have a larger, denser, more strongly self-gravitating ``planet" compared to the less massive disks, yet still have a smaller $C_1/C_0$ ratio. Shibata et al. \cite{Shibata:2021sau} found that increasing the disk mass \textit{at a constant compactness}, i.e. a constant $r_{\mathrm{out}}/M_{\mathrm{BH}}$, caused the growth timescale to \textit{decrease} and the saturation relative amplitude to \textit{increase}. However, here we instead keep $r_{\mathrm{in}}$ and the rotation law fixed, allowing the outer radius $r_{\mathrm{out}}$ to increase and the compactness to decrease with increasing disk mass (see Table \ref{tab:id}). Shibata et al. also found that decreasing compactness, at a constant disk mass, \textit{increases} the growth timescale and \textit{decreases} the saturation relative amplitude, so our results are broadly consistent. 

We fit growth rates $\vert C_m/C_0 \vert \propto e^{\sigma_m t}$ to the roughly linear parts of the curves in Fig. \ref{fig:modes} and report the results in the second and fifth columns of Table \ref{tab:mode_data}. For the $m = 1$ PPI we see that the massless case has a growth rate $\sigma_1 P_c = 0.84 \sim 1$, similar to what is predicted from idealized linearized theory \cite{Balbus1991}. Then, as the disk mass increases, the growth rate decreases to $\sigma_1 P_c = 0.48$ for case A3. 

We also see a strong dependence on the initial angular momentum profile of the disks, parameterized by $q$. In contrast with the A cases, the growth rate of the $m = 1$ PPI in the B cases with $q = 1.85$ is sufficiently slow that they do \textit{not} show the development of a clear, large-amplitude, $m = 1$ blob or spiral by the endpoint of our simulations, as one can see in Fig. \ref{fig:PanelB}, with no significant increase in the maximum rest-mass density (the colored dashed lines in the top panel of Fig. \ref{fig:maxrho}). 

In previous studies \cite{Shibata:2021sau,Tsokaros_2022a,Wessel:2020hvu} it was found that the growth of higher-order azimuthal modes occurs after, and is driven by, the dominant $m = 1$ PPI. However, a key finding of our latest simulations is that, for disks with a larger mass like cases A2 and A3 or the $q = 1.85$ B cases, where the growth of the $m = 1$ PPI is sufficiently delayed, an $m = 2$ ellipsoidal instability can occur \textit{first}, and dominate the disk dynamics until the $m = 1$ PPI can grow to overtake it. This ellipsoidal mode can be seen in the $t/P_c = 17$ snapshot of the equatorial density of the A3 case in the middle-bottom panel of Fig. \ref{fig:PanelA} and in the panels in Fig. \ref{fig:PanelB}. 

In the bottom panel of Fig. \ref{fig:modes} one can see that the $C_2$ mode for the A3 case grows between $t/P_c = 0$ and $\sim 7$, then saturates. That behavior is similar to that shown in \eg \cite{Woodward1994} Fig. 11. To aid comparison between different $m$ modes the different $\vert C_m \vert / C_0$ curves are also shown in Fig. \ref{fig:modes15_compare} in Appendix \ref{app:modes}, grouped by case. In the subplot for case A3, top right of Fig. \ref{fig:modes15_compare}, one can see that the $C_2$ mode (orange) \textit{leads} the growth of the $C_1$ mode (blue) before $t/P_c \sim 14$, in the regime where the $m = 2$ PPI is dominant. However, by $t/P_c \sim 15$ the $m = 1$ PPI has grown sufficiently to dominate the evolution, with $C_1$ overtaking $C_2$, and the $m = 1$ mode keeps growing until it saturates at $t/P_c \sim 20$. The growth rates of the $m = 2$ mode (for the linear regime before $t/P_c \sim 5$) are roughly $\sigma_2 P_c \sim 1.5$ for the A cases and $\sigma_2 P_c \sim 1$ for the B cases (Table \ref{tab:mode_data}). Notably, the growth rate does \textit{not} seem to be suppressed by increasing disk mass, unlike for the $m = 1$ PPI. However, we do see that it is affected by the initial angular momentum distribution, as the B cases with $q = 1.85$ have saturation amplitudes for the $C_2$ mode significantly below those of the corresponding A cases with $q = 1.99$ (compare the red solid and red dashed $C_2$ curves at $t/P_c \sim 12$ in Fig. \ref{fig:modes}). Analysis of the radius-dependent mode profile, $C_2(r,t)$, for the $m = 2$ mode suggests that it is a physical eigenmode of the system (see Appendix \ref{app:m2_eigenmode}).  

\begin{figure}[tbp] 
\begin{center}
\includegraphics[width=0.99\columnwidth]{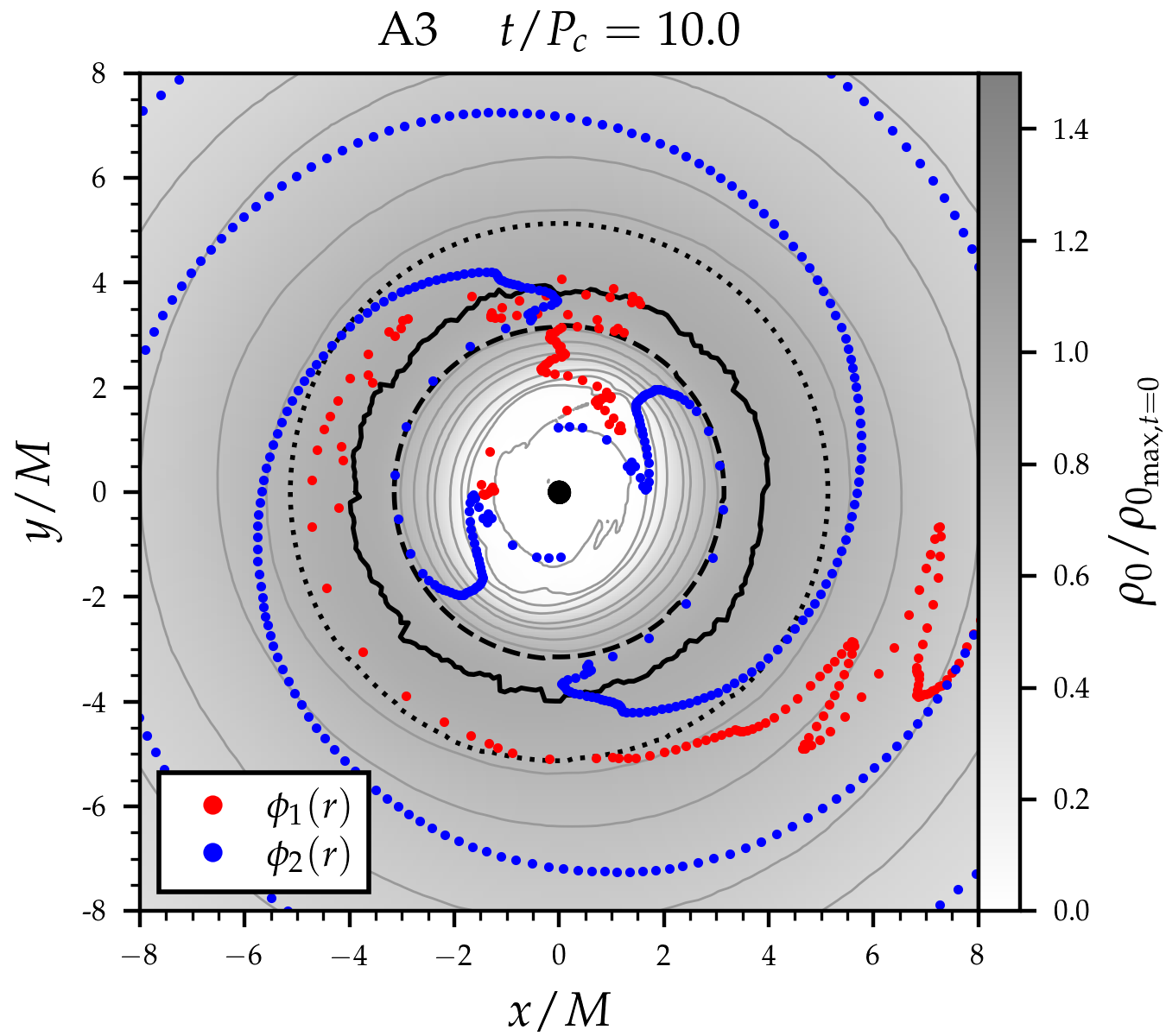}
\caption{A ``$\phi_m - r$" diagram for the $m = 1$ and $m = 2$ density modes of the A3 case at $t/P_c = 10.0$, showing the phase angle of the $m = 1$ (red) and $m = 2$ (blue) rest-mass density azimuthal mode as a function of radius. The rest-mass density on the equatorial plane is shown with the gray pseudocolor plot, with contour lines added to help show the loci of constant density in the central region. The black solid line shows the locus of maximum density, and the black dotted and black dashed lines show the corotation radii for the $m = 2$ and $m = 1$ modes, respectively. The break at the corotation radius with an outer spiral is the smoking-gun indication that the $m = 2$ mode is a PPI or ``P" mode.}
\label{fig:phi_m_vs_r}
\end{center}
\end{figure}

The growth of $m = 2$ modes has been discussed in the literature of Newtonian self-gravitating disks, stars, and ellipsoids \cite{Lodato:2007hmf,Andalib:1997}. Newtonian studies \cite{Goodman1988,Papaloizou89,Christodoulou1992,Christodoulou1993} find that for sufficiently strong self-gravity the PPI is suppressed for all values of $q$, and different non-axisymmetric instabilities develop. These are the ``I" or ``intermediate" mode that leads to fission and the ``J" or ``Jeans" mode that leads to local fragmentation. These dynamical instabilities, unlike the PPI (which is also called a ``P" mode in the literature), are not purely hydrodynamic, and require a certain degree of self-gravity to manifest. Ostriker \& Peebles (1973) \cite{Ostriker:1973} argued that rapidly rotating self-gravitating systems are subject to an $m = 2$ bar-mode dynamical instability if $\vert T/W \vert \gtrsim 0.14$, where $\vert T/W \vert$ is the ratio of kinetic energy to gravitational binding energy. Woodward, Tohline \& Hachisu (1994) \cite{Woodward1994} conducted numerical simulations of self-gravitating tori, finding that an $m = 2$ distortion arises for $\vert T/W \vert$ above a threshold that depends on the disk to central object mass ratio $M_{\mathrm{disk}}/M_c$. In \cite{Tohline:1990A,Woodward1994} it was found that disks with $M_{\mathrm{disk}}/M_c = \infty$, with vanishing central mass, develop a $m = 2$ I-mode for $\vert T/W \vert \gtrsim 0.16$. For smaller mass ratios the stability threshold increases, and disks with $M_{\mathrm{disk}}/M_c < 1$ were found to have a threshold of $\vert T/W \vert \sim 0.3$ to $0.4$ (see also \cite{Shlosman:2026lqy}). Christodoulou (1995) \cite{Christodoulou:1995} developed a slightly different stability criterion based on angular momentum, primarily for uniformly rotating systems. When extended to a differentially rotating disk, it gives a similar critical threshold of $\vert T/W \vert \sim 0.255$\footnote{Applying \cite{Christodoulou:1995} Eq. (3.4) with a critical $\alpha$ of $0.35$ and $f = 1$.}. Notably, all our disks have $\vert T/W \vert \lesssim 0.2$ (see Table \ref{tab:id}), indicating that they are unlikely to be unstable to the I- or J-modes.

Another way to distinguish between the different unstable eigenmodes is to examine their radial profile. A ``$\phi_m - r$" diagram showing the phase angle for the $m = 1$ and $m = 2$ azimuthal Fourier modes as a function of radius for the A3 case at $t/P_c = 10.0$ is shown in Fig. \ref{fig:phi_m_vs_r}. The blue dots correspond to the $m = 2$ phase angle, and clearly show the characteristic pattern for a PPI mode or ``P" mode, with a break at the corotation radius and an outer spiral (compare with Fig. 10 in \cite{Woodward1994}). The ``$\phi_m - r$" profile for an $m = 2$ I-mode is quite different, with very little spiral character (see Fig. 5 in \cite{Woodward1994}). Hence, we conclude that the $m = 2$ eigenmode we observe is the $m = 2$ PPI or P-mode, not an I-mode. This explains how it can manifest in our disks despite their low $\vert T/W \vert$, as the PPI, a pure hydrodynamic instability, does not require self-gravity.  

\begin{figure}[tbp]
\begin{center}
\includegraphics[width=0.99\columnwidth]{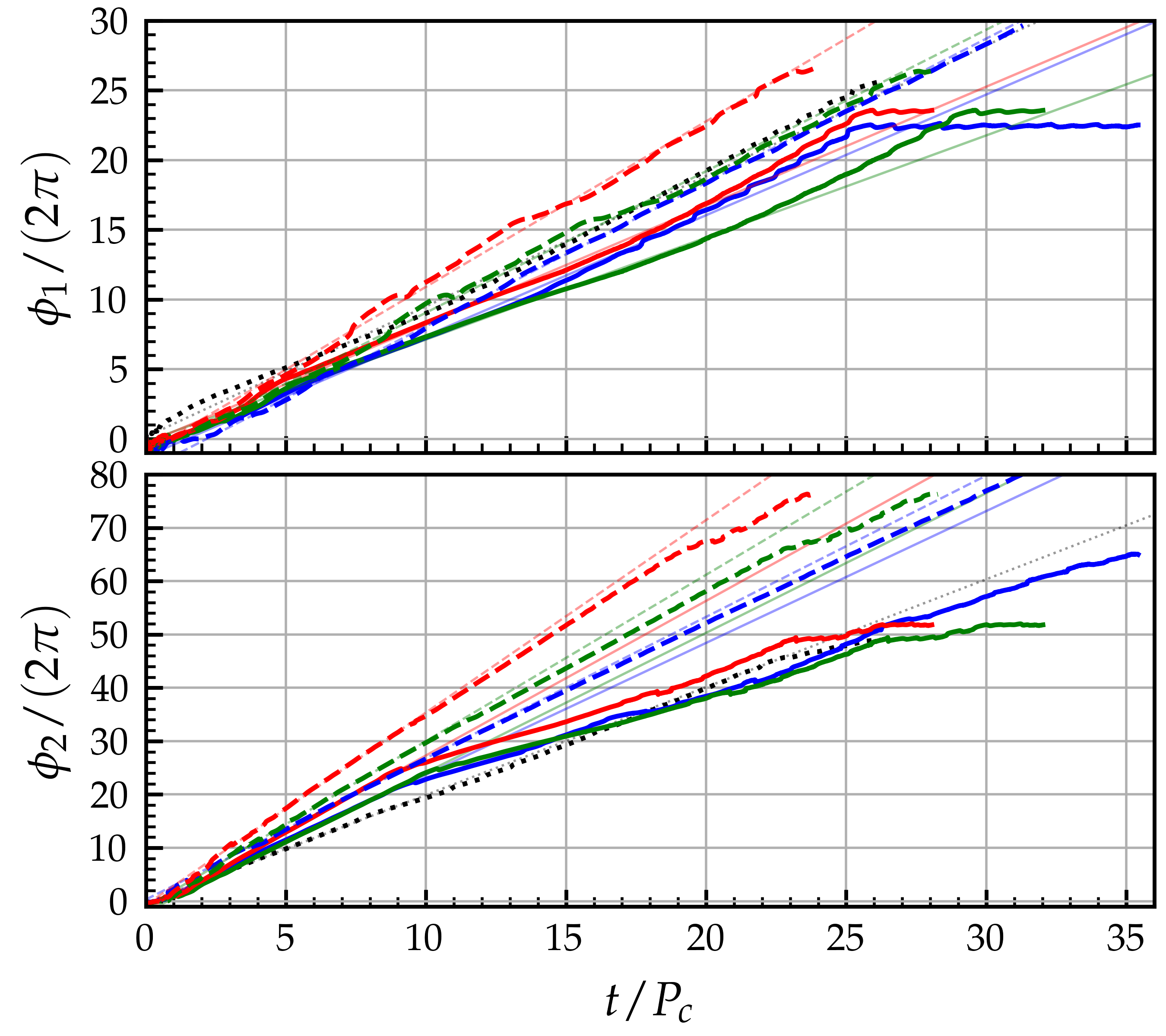}
\caption{Phase angle $\phi_m$ of the $m=1$ and $m=2$ modes for all models. In thinner faded lines we also show a fit to a constant pattern speed. For the $m=2$ mode, we use only the first 10 periods for the fit, to capture the regime where the $m = 2$ PPI is not dominated by the $m = 1$ mode. The colors and line styles used for each case are as in Fig. \ref{fig:modes}.}
\label{fig:phase}
\end{center}
\end{figure}

In Fig. \ref{fig:phase} we show the phase angle of the $m = 1$ and $m = 2$ PPI modes, with linear trendlines fitted to the growing portion of the curves. The pattern speed $\Omega_{p,m}$ can be determined by the slope of the lines. After the unstable modes saturate, the phase angles eventually asymptote to a constant, as seen in previous works  \eg \cite{Tsokaros_2022a}. The pattern speed for the $m=1$ mode, $\Omega_{p,1}$, for the near-massless case is very close to $\Omega_c := 2\pi/P_c$, the initial angular velocity of the radius of maximum density, as can be seen in Table \ref{tab:mode_data}. Then, for the more unstable A cases, as the disk mass increases, the ratio of the the pattern speed to $\Omega_c$ \textit{decreases} and the corotation radius $r_{\mathrm{cr},1}$ moves \textit{outwards}, as the self-gravity of the overdensity formed has a larger impact. For the B cases, the density barely increases and no larger ``blob" forms, so there is little effect from the self-gravity; hence, the pattern speed remains close to $\Omega_c$ and the corotation radius stays close to $r_c$.
 
For the $m=2$ mode the picture is slightly different. In the bottom panel of Fig. \ref{fig:phase} we show the $\phi_2$ angle vs time. One can see that the A cases (solid lines) show a marked transition from a faster pattern speed at early times to a slower pattern speed at later times. Let us first focus on the early-time behavior, before the $m=1$ blob forms. The near-massless case again shows a pattern speed very close to $\Omega_c$ and a corotation radius close to $r_c$; however even for the A1 and B1 cases, with $M_0/M_{\mathrm{BH}} \sim 1$ to $2\%$, we see the pattern speed is significantly larger than $\Omega_c$ and the corotation radius is significantly smaller than $r_c$. This holds for all B cases. While increasing self-gravity causes the $m=1$ mode to move outwards in the disk, it has the \textit{opposite} effect for the $m=2$ mode. Increasing $M_0/M_{\mathrm{BH}}$ causes the ratio of the pattern speed $\Omega_{p,2}$ to $\Omega_c$ to \textit{increase} and the corotation radius $r_{\mathrm{cr},2}$ to move \textit{inwards} (see Appendix \ref{sec:trends} for simple linear fits of the data for the A cases in Table \ref{tab:mode_data} with respect to disk-to-BH mass ratio).

The change in the slope of $\phi_2$ vs time for the A cases (solid colored lines) in Fig. \ref{fig:phase} is the result of the formation of the larger $m = 1$ overdense blob, which induces mode-locking between the $m = 1$ and $m = 2$ modes via its gravitational torque \cite{Sellwood:2022,Amin:2006} and thus causes the $m = 2$ pattern frequency $\Omega_{p,2}$ to closely match $\Omega_{p,1}$. The B cases also show a change in the pattern frequency $\Omega_{p,2}$ around $t/P_c \sim 10$, although it is a smaller change than for the A cases and $\Omega_{p,2}$ remains significantly larger than $\Omega_{p,1}$. This change may instead be due to the distortion of the disk induced by the $m = 2$ mode itself.

\begin{figure}[tbp]
\begin{center}
\includegraphics[width=0.99\columnwidth]{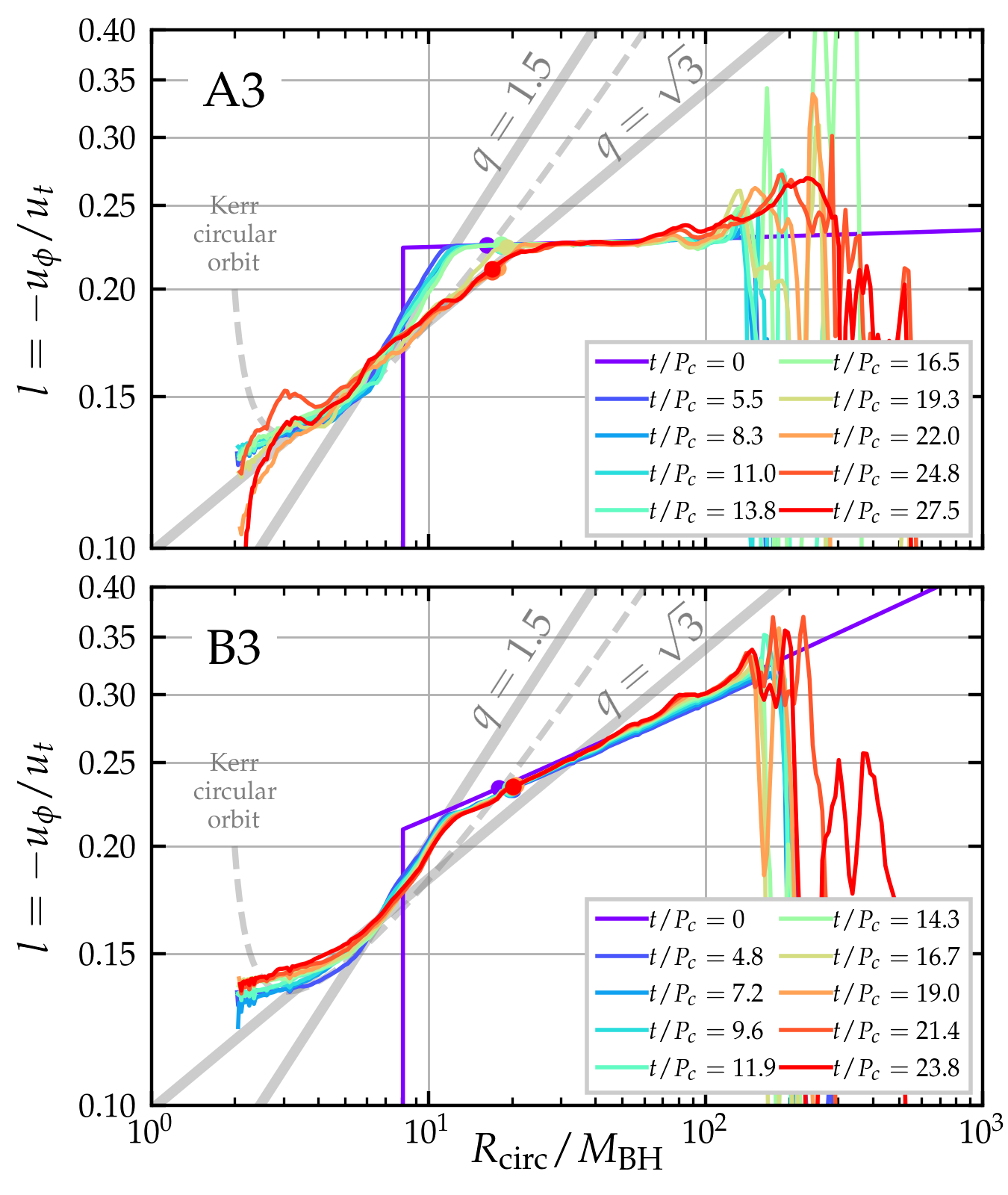}
\caption{The azimuthally averaged specific angular momentum $l = -u_{\phi}/u_t$ vs circumferential radius $R_{\mathrm{circ}}$ in the equatorial plane, on a log-log scale, for the A3 and B3 cases. The colors indicate different times in the simulation, and the filled circles correspond to the radius of maximum azimuthally averaged rest-mass density on the equatorial plane. We also show trendlines for $q = 1.5$, the value for Keplerian rotation, for $q = \sqrt{3}$, the critical threshold for stability $q_c$ for Newtonian disks (both shown with thick gray lines), and the curve for circular geodesic prograde orbits around the Kerr black hole (dashed gray curve).}
\label{fig:ell_vs_r}
\end{center}
\end{figure}

In Fig. \ref{fig:ell_vs_r} we show the profiles of the azimuthally averaged specific angular momentum $l = -u_{\phi}/u_t$ vs the circumferential radius $R_{\mathrm{circ}}$ for two cases: A3, representative of the A cases, in the top panel and B3, representative of the B cases, in the bottom panel. The profile is shown at different times in the simulation with different colored lines, with the $t = 0$ profile in purple. The circular dot marks the radius of maximum azimuthally averaged rest-mass density. We also show trendlines for the $q = 1.5$ (Keplerian) and $q = \sqrt{3}$ profiles and for particles on circular prograde geodesic orbits around the black hole in a Kerr spacetime.

One can see that between around $R_{\mathrm{circ}}/M_{\mathrm{BH}} \sim 30$ and $R_{\mathrm{circ}}/M_{\mathrm{BH}} \sim 100$ the profile remains close to the initial $t = 0$ values. At larger radii the density becomes very small and the angular momentum consequently becomes highly variable. At smaller radii, inside the radius of maximum rest-mass density, we get more interesting behavior showing two regimes. When the $m = 1$ PPI mode is not dominant, before $t/P_c \sim 20$ for the A3 case and throughout for the B cases, we see that the angular momentum profile tends towards the Keplerian $l = M(R_{\mathrm{circ}}/M)^{1/2}$ profile, shown by the grey $q = 1.5$ trendline, down to $R_{\mathrm{circ}}/M_{\mathrm{BH}} \sim 6$ inside of which it approximately follows the curve for circular orbits around the Kerr black hole.

However, as the $m = 1$ PPI mode grows, it enters a second regime, moving towards the $q = q_c = \sqrt{3}$ curve, which corresponds to the threshold of stability. One can see that, by the time the $m = 1$ mode growth saturates for the A3 case at $t/P_c \sim 20$, the inner part of the disk inside of the radius of maximum density lies on the $q = q_c$ curve, so is no longer unstable to further growth of the PPI. While the outer part of the disk retains a PPI-unstable profile, it is possible that the mechanism of the PPI, involving the coupling of waves from the inner and outer disk edges, respectively, across the corotation radius \cite{Goldreich1986}, requires both the inner and outer parts of the disk to be unstable for the mode to grow. 

\setlength{\tabcolsep}{3pt}
\begin{table}[!tbp]           
\caption{Mode growth, pattern speed, and corotation radius for the $m=1$ and $m=2$ modes. For the A cases the pattern speed for the $m=2$ modes is measured in the early phase of the evolution, before the $m=1$ overdensity dominates.}                   
\begin{tabular}{c c c c c c c}
    \hline
    \hline
    Model & $\sigma_1 P_c$ & $\Omega_{p,1}/\Omega_c$ & $r_{\mathrm{cr},1}/r_c$ & $\sigma_2 P_c$ & $\Omega_{p,2}/\Omega_c$ & $r_{\mathrm{cr},2}/r_c$\\
    \hline
    \hline
    ML & $0.84$ & $0.94$ & $1.04$ & $1.41$ & $1.01$ & $1.00$ \\
    \hline
    A1 & $0.78$ & $0.87$ & $1.08$ & $1.43$ & $1.24$ & $0.89$ \\
    A2 & $0.70$ & $0.73$ & $1.18$ & $1.48$ & $1.31$ & $0.87$ \\
    A3 & $0.48$ & $0.68$ & $1.23$ & $1.52$ & $1.47$ & $0.81$ \\
    \hline
    B1 & $0.32$ & $1.03$ & $0.98$ & $1.05$ & $1.32$ & $0.85$ \\
    B2 & $0.2$ & $1.02$ & $0.99$ & $1.17$ & $1.56$ & $0.77$ \\
    B3 & $0.2$ & $1.03$ & $0.98$ & $0.9$ & $1.78$ & $0.72$ \\
    \hline
    \hline
\end{tabular}
\label{tab:mode_data}
\end{table}

The bottom panel of Fig. \ref{fig:maxrho} shows the dimensionless spin of the central black hole vs time. We see that all cases show a decrease in dimensionless spin by the end of the simulation, due to the accretion of material onto the black hole. The angular momentum of the black hole $J_{\mathrm{BH}}$ increases, but the square of the black hole mass $M^2_{\mathrm{BH}}$ increases faster, so the dimensionless spin decreases. Comparing between the cases, the most important parameter is the mass of the disk, with larger mass disks (A3 and B3 cases) producing both larger torques and more accretion, so consequently a larger change in spin. Conversely, the angular momentum profile, parameterized by $q$, is relatively unimportant, with only small differences between the corresponding A and B cases.

\begin{figure}[tbp] 
\begin{center}
\includegraphics[width=0.99\columnwidth]{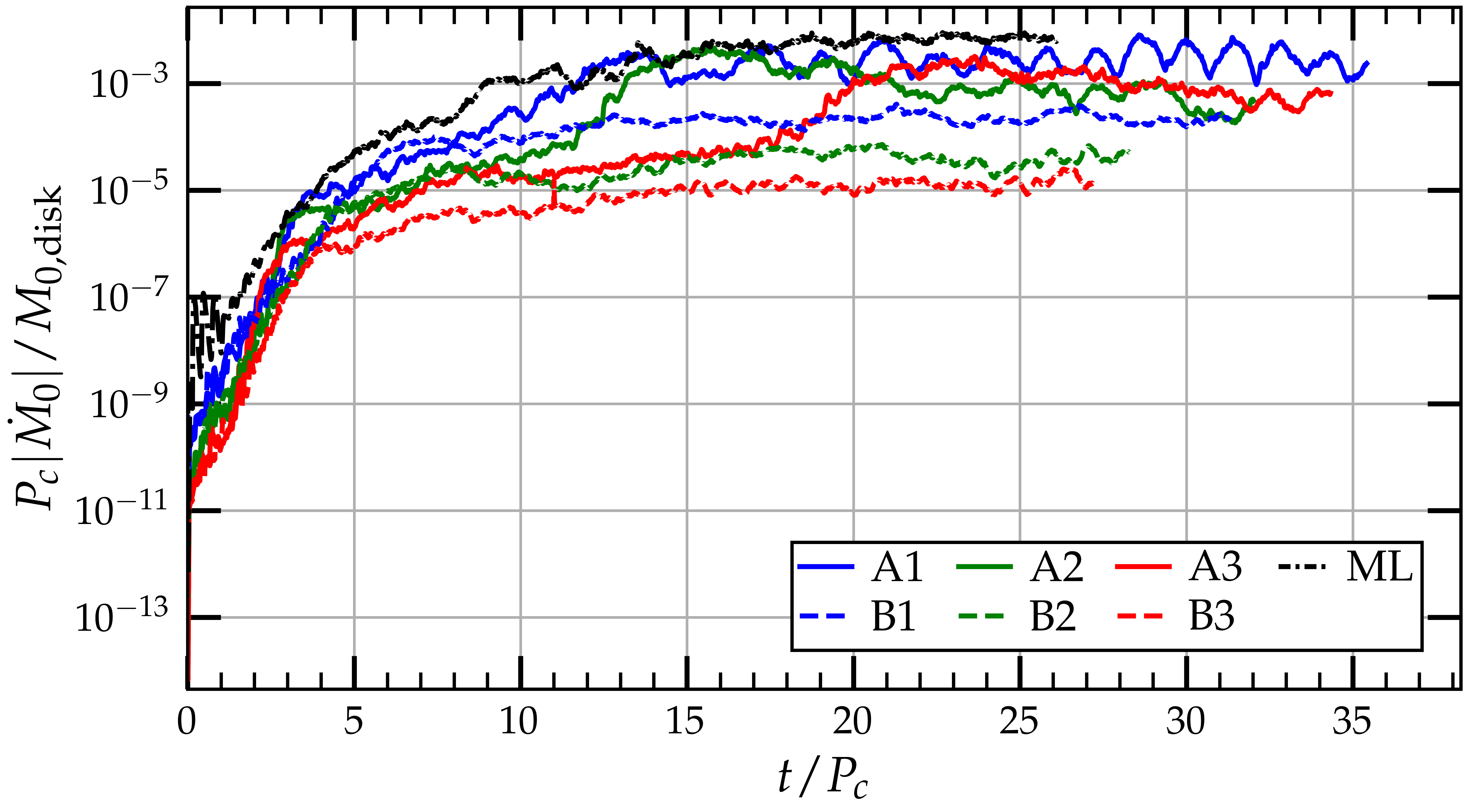}
\caption{Rest-mass accretion, normalized by the initial orbital period at the radius of maximum density $P_c$ and the initial rest mass $M_0$. The colors and line styles used for the different cases are the same as in all other figures.}
\label{fig:M0dot}
\end{center}
\end{figure}

In Fig. \ref{fig:M0dot} we show the rest-mass accretion rate onto the black hole normalized by the initial disk rest mass $M_0$. Here we see that, relative to the mass of the disk, the near-massless ML case accretes most quickly while the B3 case accretes the slowest. All cases show initial exponential growth in the accretion with timescale $P_c$ and then eventually reach a steady state. As one would expect, saturation of the PPI instability for the ML and A cases is associated with an increase in the accretion rate. From the steady-state accretion rate we can estimate that the lifetimes of the disks range from $\sim 190 P_c$ for the ML case to $\sim 75000 P_c$ for the B3 case. 

\begin{figure}[tbp] 
\begin{center}
\includegraphics[width=0.99\columnwidth]{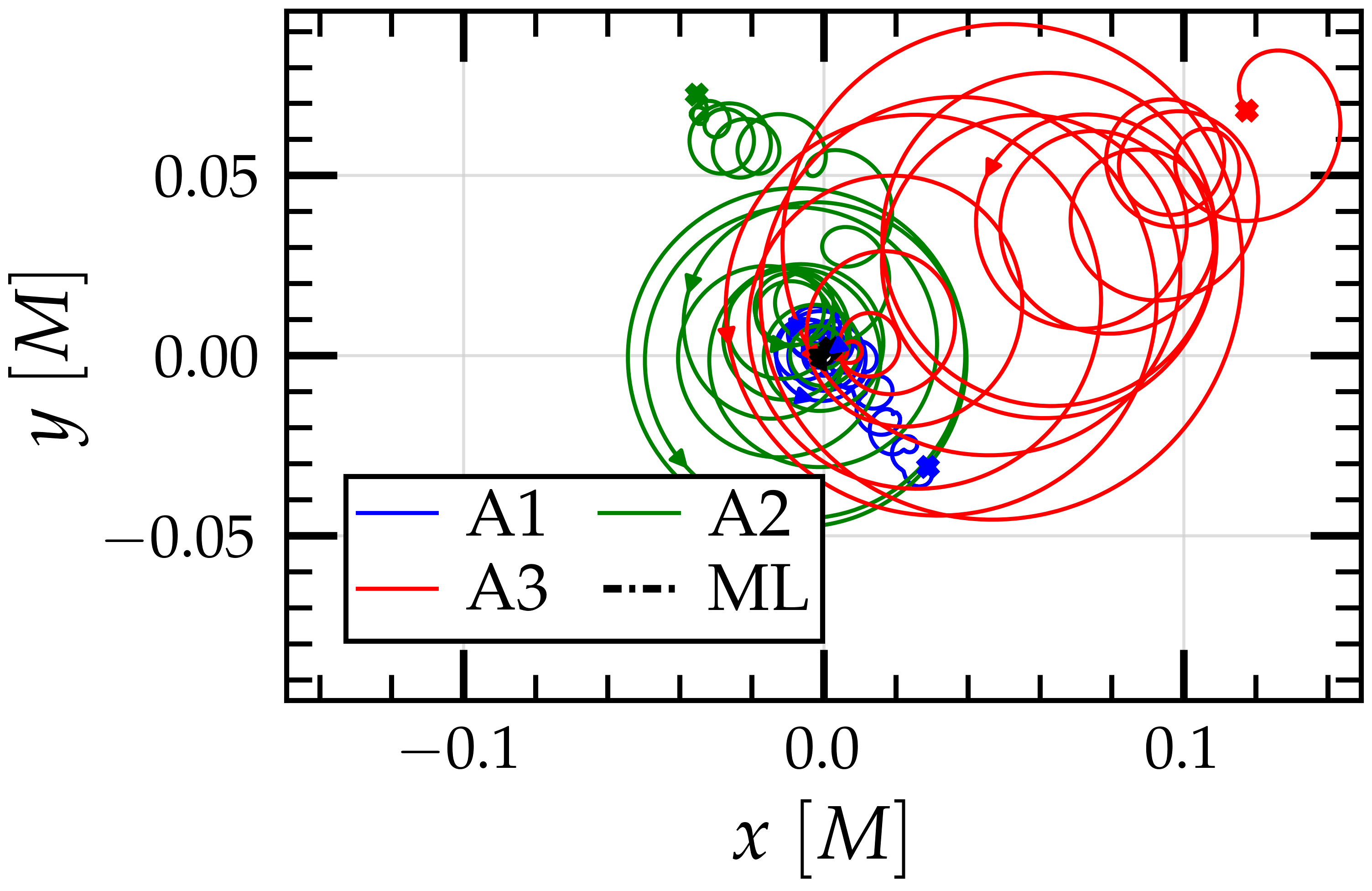}
\caption{Trajectory of the BH center for the ML and A cases.}
\label{fig:CentersA}
\end{center}
\end{figure}

In Fig. \ref{fig:CentersA} we show the trajectory of the center of the black hole for the ML case and the A cases. We see the characteristic outspiralling associated with the formation of the $m=1$ PPI and the spiral arm of matter in the disk, resulting from the conservation of the center of mass and linear momentum in the system, as previously reported in \eg \cite{Tsokaros_2022a}. This, again, scales with the mass of the disk, with the A3 case (red) producing the largest displacement of the black hole. As in \cite{Tsokaros_2022a} we see the largest radius of curvature for the black hole trajectories during the growing phase of the dominant instability, with a smaller radius of curvature once the instability has saturated. The maximum displacement is still less than $\sim10\%$ of the black hole radius.

In summary, our results demonstrate that for an unstable $q$ (between $q_c$ and 2) at fixed $r_{\mathrm{in}}$ and rotation law, increasing the mass ratio of the disk to the black hole \textit{delays} the growth of the $m = 1$ PPI mode. For fixed mass ratio, decreasing the $q$ also \textit{delays} and \textit{suppresses} the growth of the $m = 1$ PPI mode. If the growth of the $m = 1$ PPI mode is sufficiently delayed, then the $m = 2$ PPI mode has time to grow first. In the next section we will discuss the gravitational wave signals associated with these density modes. 

\subsection{Multimessenger signals: gravitational waves}
\label{sec:GWs}

\begin{figure}[h]
\begin{center}
\includegraphics[width=0.99\linewidth]{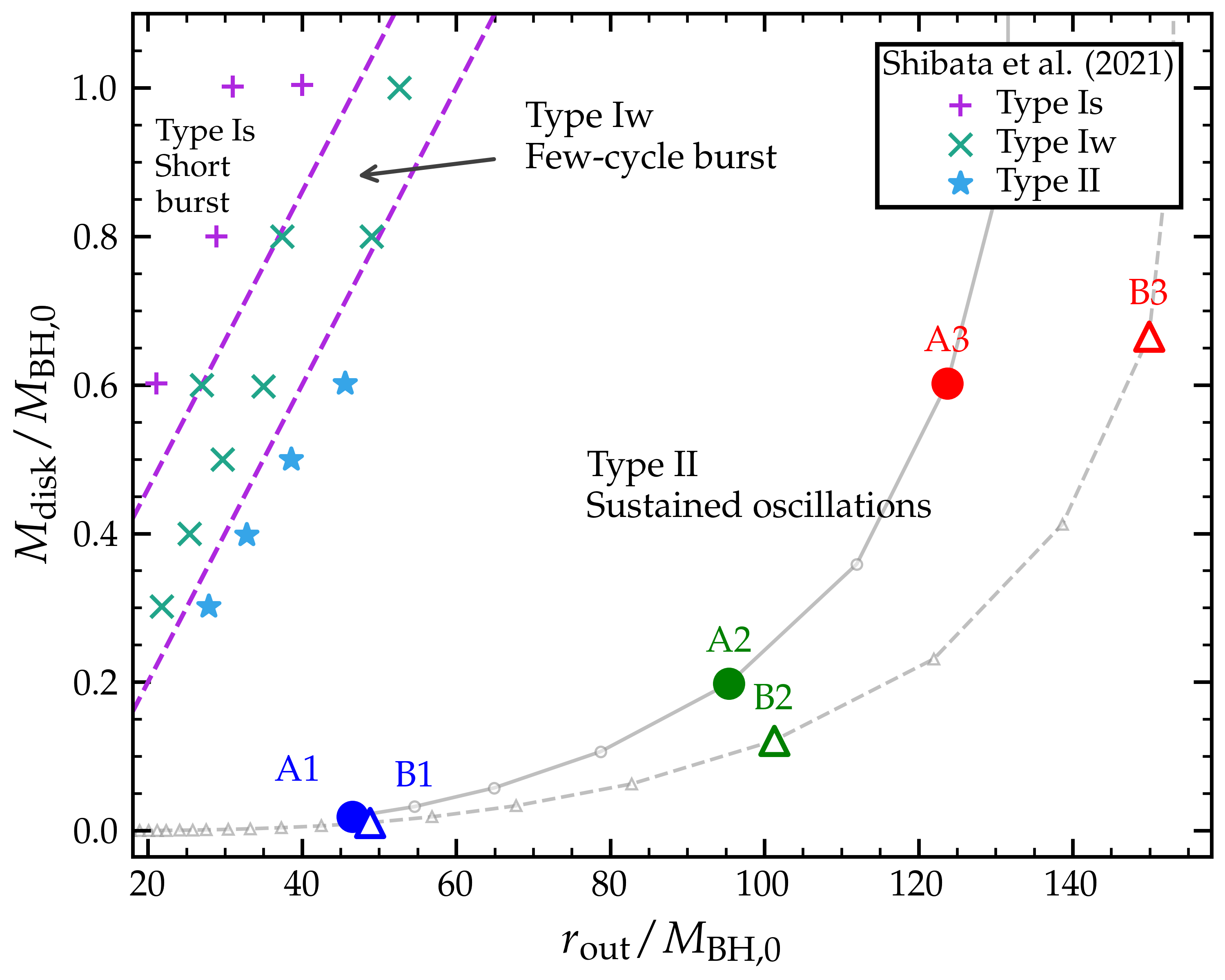}
\caption{Reproduction of the classification presented in \cite{Shibata:2021sau} Fig. 5 in the plane of $M_{\mathrm{disk}}/M_{\mathrm{BH},0}$ vs $r_{\mathrm{out}}/M_{\mathrm{BH},0}$ with our cases added. The full sequences of disks with constant $r_\mathrm{in}$, rotation law, and polytropic constant $K$ from which our A and B cases are drawn are shown with gray solid and gray dashed lines, respectively.}
\label{fig:shibata_compactness_comp}
\end{center}
\end{figure}

Black holes with massive disks are excellent candidates for multimessenger signals: the accretion of material onto the black hole will produce extensive electromagnetic emission \cite{Wessel:2023jng,Ruiz:2026ytb}, and the time-varying quadrupole that develops due to the unstable nonaxisymmetric modes can produce significant long-lived GWs \cite{Kiuchi:2011re,Mewes2015,Mewes2016,Wessel:2020hvu,Tsokaros_2022a,Shibata:2021sau,Wessel:2023jng,Ruiz:2026ytb}. 
In those works it was found that an initial burst of gravitational radiation is generated when the $m = 1$ PPI first saturates, with the signal then decaying down to a low, persistent quasi-monochromatic amplitude. The dominant frequency of the signal was $\sim 2 \Omega_{p,1} \sim 2\Omega_c$, the pattern frequency of the $m = 1$ density mode, and the amplitude of the signal scales as $r h \sim (r_c \Omega_c)^2$ as discussed in \cite{Lai:1994,Wessel:2020hvu,Shibata:2021sau,Tsokaros_2022a}. As such the signal is closely dependent on the initial parameters and subsequent evolution of the disk. Shibata et al. (2021) \cite{Shibata:2021sau}, evolving disks with a DD2 equation of state and effective $q \approx 1.75$, sorted the signals from BH-disk systems of different disk-to-black-hole mass ratios and disk compactness into three categories (see Fig. \ref{fig:shibata_compactness_comp}): type Is, corresponding to a short, large-amplitude burst, rapidly decaying to a much lower amplitude quasi-periodic signal; type Iw, which is like Is but with a longer burst spanning a few wave cycles; and type II with a long burst with an amplitude not much higher than the subsequent long-lived signal. The purple dashed lines in Fig. \ref{fig:shibata_compactness_comp} show the divisions between the categories suggested by Shibata et al. The type Is was attributed to the highest-mass, most compact disks, where the large $m = 1$ overdensity on PPI saturation gives strong gravitational torques that rapidly eject disk matter from the high-density region, settling down to a weakly emitting, lower-density disk on a short timescale. In contrast, type II corresponds to the less compact regime, whereby the $m = 1$ overdensity is less extreme and persists on a longer timescale. As can be seen from Fig. \ref{fig:shibata_compactness_comp} our cases fall squarely within the ``type II" regime part of the mass ratio vs compactness diagram from Shibata et al. \cite{Shibata:2021sau}, as our disk sequences (with constant inner radius, fixed rotation law, and constant polytropic EoS parameters $K,\Gamma$) produce, in general, less-compact disks. 

\begin{figure*}[tbp]
\begin{center}
\includegraphics[width=0.99\linewidth]{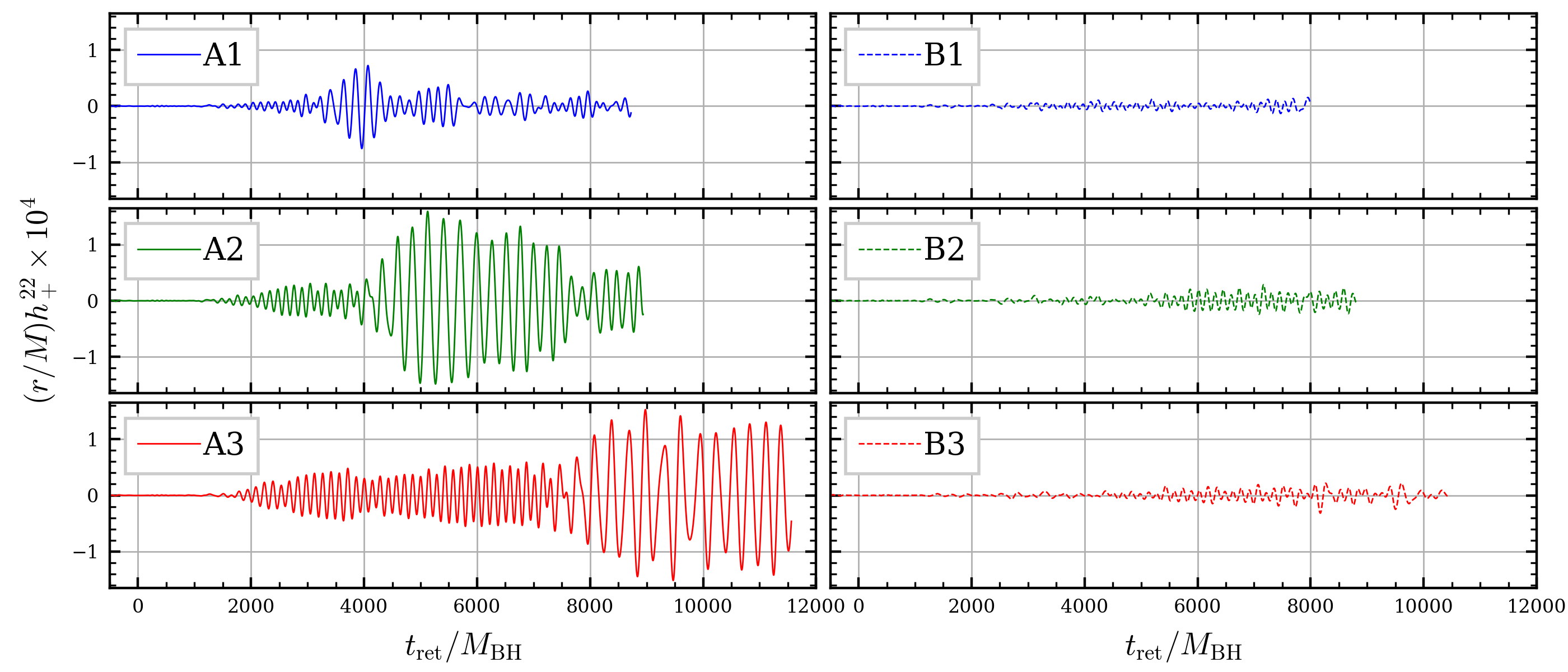}
\caption{The $l=m=2$ mode of the $h_+$ gravitational wave strain waveform for the A and B cases, measured at $r/M_{\mathrm{BH}} = 2800$. Time is given in units of $M_{\mathrm{BH}} = 0.25(M_{\mathrm{BH}}/(50 M_{\odot}))\mathrm{ms} = 4.9(M_{\mathrm{BH}}/(10^3 M_{\odot}))\mathrm{ms} = 1.0(M_{\mathrm{BH}}/(2 \times 10^5 M_{\odot}))\mathrm{s}$.}
\label{fig:hplus_combined22}
\end{center}
\end{figure*}

\begin{figure*}[tbp]
\begin{center}
\includegraphics[width=0.99\linewidth]{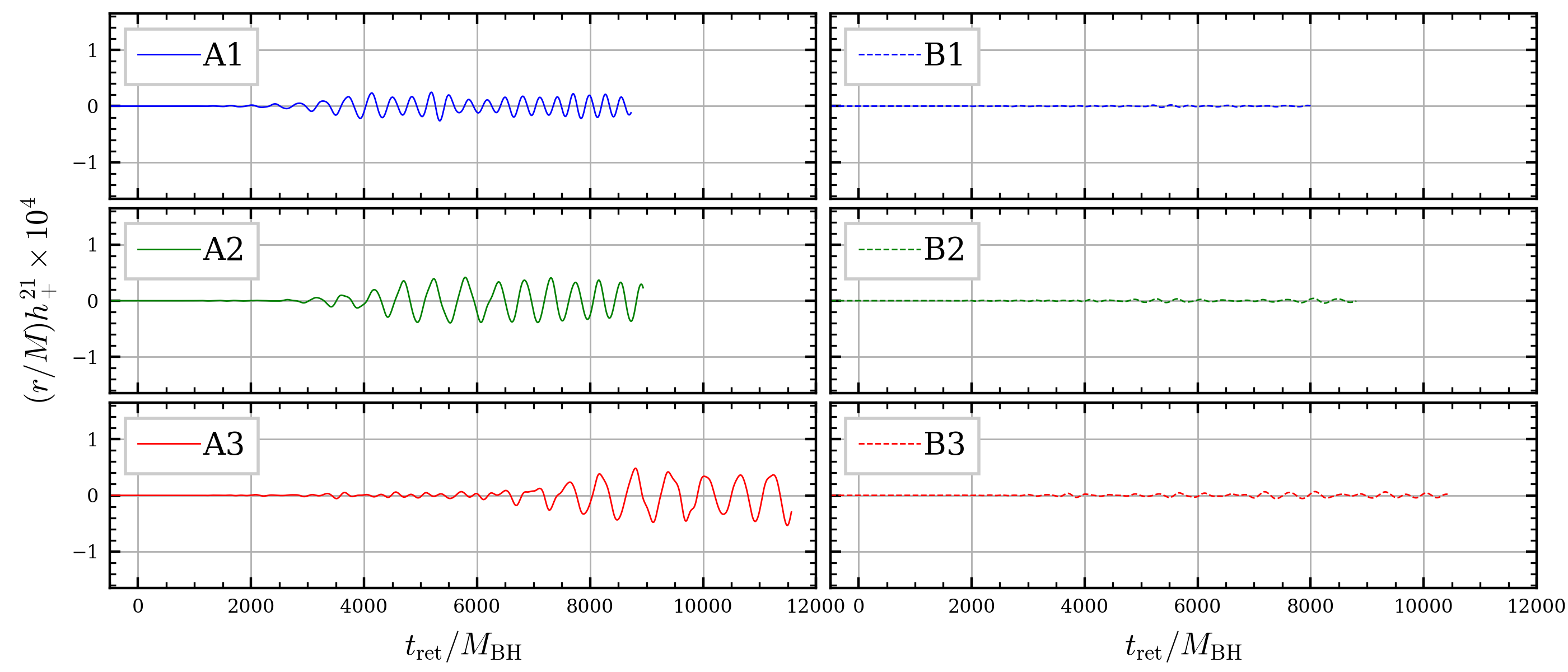}
\caption{The $l=2$, $m=1$ mode of the $h_+$ gravitational wave strain waveform for the A and B cases, measured at $r/M_{\mathrm{BH}} = 2800$. Note the higher-frequency signal due to the $m = 2$ PPI mode for the A2 and A3 cases does not show up in the $m = 1$ waveform.}
\label{fig:hplus_combined21}
\end{center}
\end{figure*}

Figs. \ref{fig:hplus_combined22} and \ref{fig:hplus_combined21} show the dominant $l=m=2$ and $l=2,m=1$ modes of the $h_{+}$ gravitational strain signal for the ``A" and ``B" cases, measured at an extraction radius of $r/M_{\mathrm{BH}} = 2800$. The ML case, as it has a near-massless disk, produces no significant gravitational wave signal. First, one can see the dramatic dependence on the initial angular momentum parameter, $q$. As the growth of nonaxisymmetric modes is much weaker in the B cases, they produce correspondingly much smaller gravitational strain amplitudes ($\sim 5 - 10$ times smaller). This demonstrates that mass ratio and disk compactness alone are \textit{not sufficient} to characterize self-gravitating disks or their gravitational wave signals, as the angular momentum distribution is also of paramount importance. 


Second, for the A cases, the maximum amplitude of the strain increases with the mass of the disk, at least when comparing case A1 (top) to cases A2 and A3 (middle and bottom, respectively), although this is partially compensated by the decrease in the \textit{relative} amplitude of the nonaxisymmetric modes (as indicated by the post-saturation $C_m/C_0$ ratios in Fig. \ref{fig:modes}). Even though the A3 disk is roughly three times more massive than the A2 disk, its maximum gravitational wave amplitude is similar, which roughly corresponds to the results for the maximum density curves in Fig. \ref{fig:maxrho}. Fig. \ref{fig:PanelA} shows that the A2 case forms a tighter, more coherent ``blob" overdensity than case A3, where the blob is spread out and more diffuse, which may account for why A3 has a similar maximum strain amplitude and maximum rest-mass density despite its larger overall disk mass.

The delayed growth of the $m = 1$ PPI, discussed in the previous section, means the time of maximum amplitude is delayed for more massive disks. The A1 $h^{22}_{+}$ waveform broadly resembles the Type II waveforms seen in previous works, with a maximum amplitude coinciding with the saturation of the $m = 1$ PPI, followed by a relatively slow decay to a smaller amplitude quasi-monochromatic signal, although we see significant variability in the amplitude and phase of the latter part of the signal, which may be associated with the periodic variability in the maximum density of the ``blob" seen in Fig. \ref{fig:maxrho} (blue line, top panel). The  $h^{21}_{+}$ waveform (Fig. \ref{fig:hplus_combined21}) shows less amplitude variability. 

However, the A2 and A3 waveforms are noticeably different from the ``Type II" standard (one might denote them ``Type III"). This is because of the $m = 2$ PPI mode, not seen in previous numerical relativity studies, which produces a distinctive higher-frequency signal at $f \sim 2\Omega_{p,2}/(2\pi)$ (see Appendix \ref{sec:GW_spectra}) prior to that produced by the overdensity from the $m = 1$ PPI. This signal starts at retarded time $t_{\mathrm{ret}}/M_{\mathrm{BH}} \sim 1900$ and lasts until the onset of $m = 1$ PPI dominance. In fact, the A1 case also exhibits a higher-frequency signal from $t_{\mathrm{ret}}/M_{\mathrm{BH}} \sim 1900$ to $t_{\mathrm{ret}}/M_{\mathrm{BH}} \sim 3200$, however the smaller amplitude makes it less obvious. For the A3 case, in particular, the high-frequency signal persists over many cycles with a consistent amplitude, spanning approximately $6000 M_{\mathrm{BH}}$, which corresponds to $\sim 1.5\mathrm{s}$ for a BH of mass $50 M_{\odot}$ and $5900\mathrm{s}$ for a BH of mass $2 \times 10^5 M_{\odot}$. 

\begin{figure}[h]
\begin{center}
\includegraphics[width=0.99\linewidth]{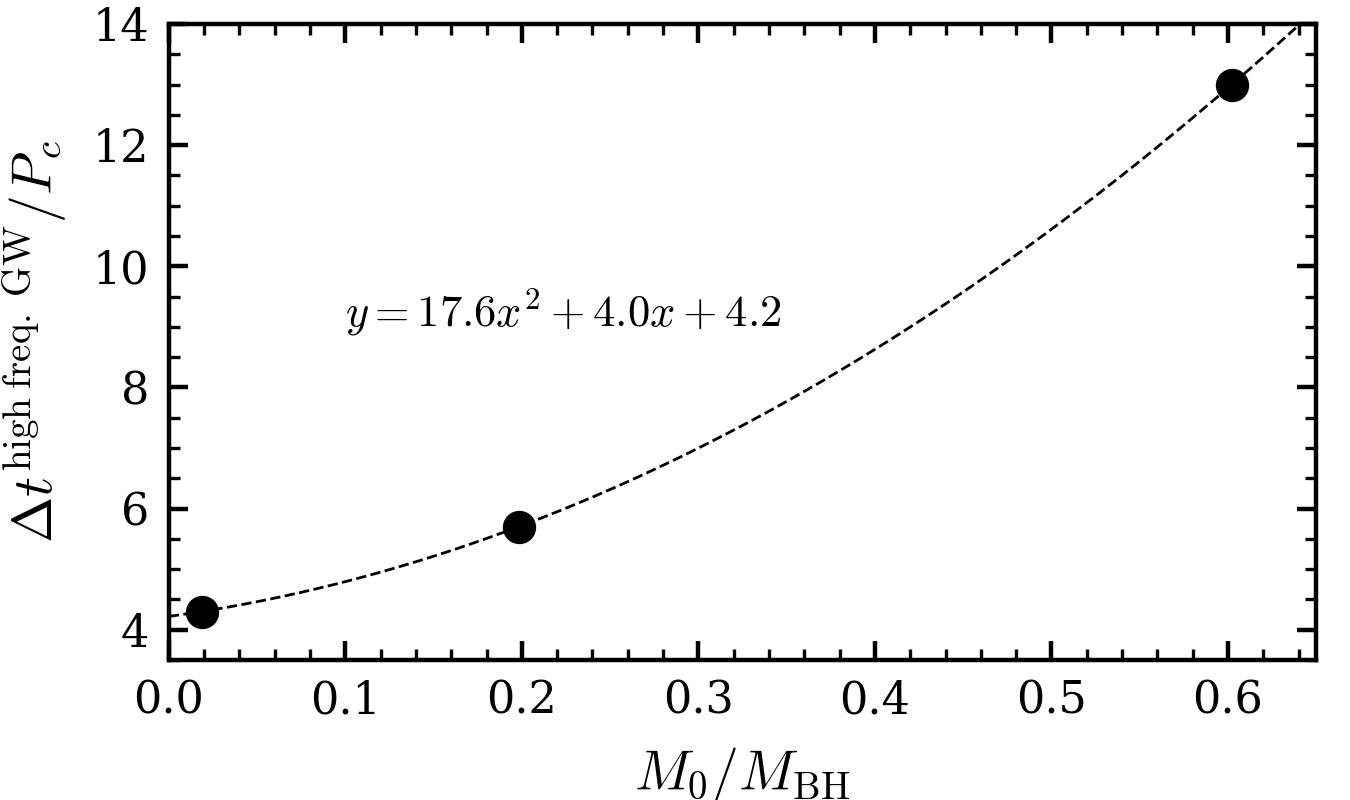}
\caption{Duration of the high-frequency component of the $l = m = 2$ $h_+$ gravitational wave signal, in units of $P_c$, vs disk-to-BH mass ratio for the three A cases. We also show a parabolic fit.}
\label{fig:Delta_t_vs_mass_ratio}
\end{center}
\end{figure} 

This high-frequency signal provides a \textbf{novel observational signature} that can be used to constrain the properties of the disk, and is one of our most important findings. As it arises from an $m = 2$ ellipsoidal density mode it does not contribute to the $l = 2, m = 1$ gravitational strain mode, as can be seen in Fig. \ref{fig:hplus_combined21} bottom left panel, which has almost zero amplitude prior to the growth of the $m = 1$ PPI mode. For the A cases, once the $m = 1$ PPI mode has grown to dominate and the overdensity ``blob" forms, the waveform transitions to a lower frequency, $f \sim 2\Omega_{p,1}/(2\pi)$, and larger amplitude, resembling the standard ``Type II" signal. For the B cases, the $m = 2$ dominates until the end of the simulations. Notice that while secondary oscillations have been reported in other highly dynamical relativistic scenarios, such as the low-frequency mode in binary neutron star post-merger remnants~\cite{Ciolfi2019,Guerra:2025cvm}, their physical origin is often debated, with possible explanations including gauge artifacts or generic 
nonaxisymmetric instabilities. In contrast, the high-frequency $m=2$ signal we identify here is unambiguously physical: it occurs long after the initial gauge transient has passed the extraction radius, and its growth rate and frequency precisely track the $m=2$ density mode ($C_2$) in the equatorial plane.

In Fig. \ref{fig:Delta_t_vs_mass_ratio} we show the duration of the high-frequency signal from the $m = 2$ density mode vs disk-to-BH mass ratio for the three A cases. These results only show the relationship for our chosen sequence of massive disks, and in general the signature from the $m = 2$ density mode will depend on both the disk-to-BH mass ratio, the disk compactness, and the initial angular momentum profile. However this serves as an illustration of how this signature might be used to constrain the properties of an astrophysical massive disk from GW observations. 

\begin{figure*}[t]
\begin{center}
\includegraphics[width=0.99\linewidth]{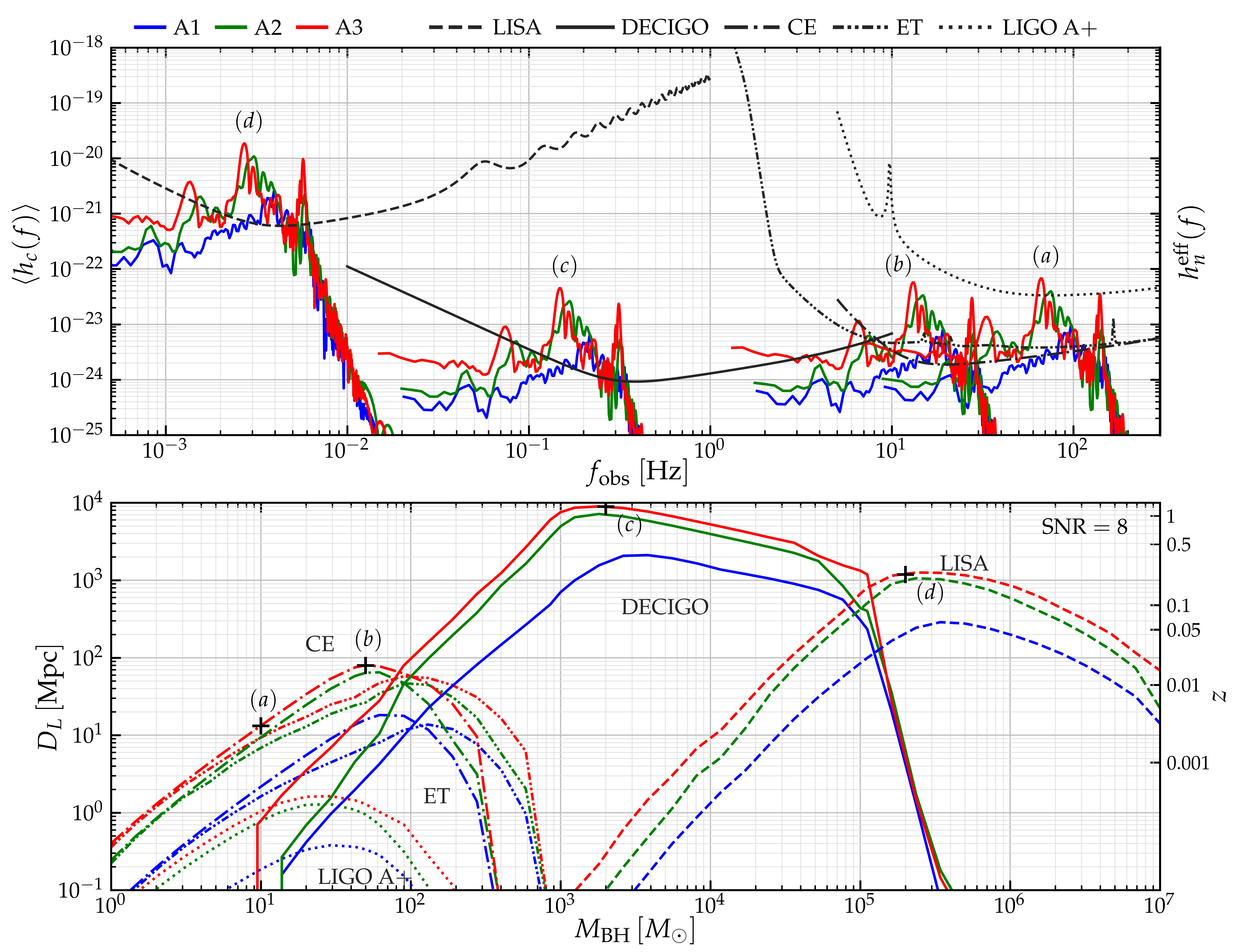}
\caption{Top: characteristic strain curves for each of the A cases for four example hypothetical sources (a)-(d) for four different astrophysically motivated black hole masses, representing the most distant systems observable with SNR$=8$ assuming the A3 waveform. The colors used for each of the A cases are the same as in all other figures. The masses and distances are: (a) $10 M_{\odot},\;13 \mathrm{Mpc}$, (b) $50 M_{\odot},\;79 \mathrm{Mpc}$, (c) $2000 M_{\odot},\;8902 \mathrm{Mpc}\;(z=1.24)$, (d) $2\times 10^5 M_{\odot},\;1184 \mathrm{Mpc}$. The characteristic strain curves are shown alongside the sky-averaged detector sensitivity curves for LIGO A+ \cite{LIGOAplusDesign}, Cosmic Explorer \cite{CEcurve}, the Einstein Telescope (D-configuration) \cite{Hild:2010id}, DECIGO \cite{DECIGO} (using the approximate analytic model in \cite{Yagi:2011wg} Eq. (5)) and LISA \cite{LISA:2017} (using \cite{Robson:2018ifk} Eq. (1)). Bottom: maximum detection distances for the three A cases over a range of BH masses, assuming a detection threshold of SNR$=8$
(sky- and polarization-averaged), with each curve labeled by its detector. The crosses show the four example hypothetical sources (a)-(d). The three peaks in the characteristic strain spectrum, from left to right, correspond to the radial epicycle frequency and the pattern frequencies of the $m = 1$ and $m = 2$ density modes, respectively (see Appendix \ref{sec:GW_spectra}).}
\label{fig:gw_detect_strain}
\end{center}
\end{figure*}

So far we have only discussed our results as expressed in dimensionless or natural units. As noted in section \ref{sec:methods}, because GR is a scale-free theory and we use a $\Gamma$-law equation of state, we are free to rescale our results to different black hole masses and characteristic timescales. In the top panel of Fig. \ref{fig:gw_detect_strain} we show the polarization-averaged characteristic strain curves for the waveforms from the three A cases with selected masses. These examples are scaled using the most massive A3 waveform ($M_0/M_{\mathrm{BH}}\sim 0.6$), representing an optimistic upper limit for the disk mass. Case (a) corresponds to a $\sim 10M_{\odot}$ black hole. While mergers of binary neutron stars or black hole-neutron star systems typically produce much less massive disks ($\lesssim 0.1 M_\odot$~\cite{Foucart:2012nc, Ruiz:2021gsv}), a $10 M_\odot$  black hole surrounded by a several-solar-mass disk could plausibly form from the collapse of a rapidly rotating massive stellar core~\cite{Lam:2026asp}. Case (b) scales to a 
$\sim 50M_\odot$ black hole, consistent with the collapse scenario~\cite{Lam:2026asp,Shibata:2021sau,Sun:2018puk,Sun2017}. Case (c) represents an intermediate-mass black hole of  $2 \times 10^3M_\odot$, which could form via runaway collapse in the early universe or in dense stellar clusters. Case (d) corresponds to a supermassive black hole of 
$2\times10^5M_\odot$, potentially associated with the massive, optically thick self-gravitating disks proposed to explain the ``Little Red Dots"~\cite{Matthee:2023utn}, or the disks which might form from a galaxy merger or AGN accretion formation scenario \cite{LyndenBell1969,Shakura1973,Paczynski1978,Mayer:2009qr}. The polarization-averaged characteristic strain (see \cite{Wessel:2020hvu} Sec. III. C.) is defined as
\begin{align}
    h_c(f) =& \;2 f \hat{h}(f), \\
    \hat{h}(f) :=& \sqrt{\frac{\vert \tilde{h}_+\vert^2 + \vert \tilde{h}_{\times}\vert^2}{2}}, 
\end{align}
where ``$\tilde{\;\;\;}$" denotes the
Fourier transform, and we compute the average over source orientation angles $\theta,\phi$ as 
\begin{equation}
    \langle h_c(f) \rangle = \frac{1}{4\pi}\int \vert h_c(f,\theta,\phi) \vert \dd \Omega.
\end{equation}
We also plot the effective noise amplitude for various current and planned GW observatories: Advanced LIGO Plus (A+) \cite{LIGOAplusDesign}, Cosmic Explorer (CE) \cite{Reitze:2019iox}, the Einstein Telescope \cite{ET1} (D configuration), DECIGO \cite{DECIGO}, and LISA \cite{LISA:2017}. The effective noise amplitude is given by
\begin{equation}
    h^{\mathrm{eff}}_n(f) := \sqrt{f S_n} / F,
\end{equation}
where $S_n(f)$ is the noise power spectral density of the detector, and $F$ is the sky- and polarization-averaged response function. The average signal-to-noise ratio (SNR) for a matched template filter is then given by \cite{Moore:2014lga}
\begin{equation}
    \mathrm{SNR}^2 = \int^{\infty}_{0} \left[\frac{\langle h_c \rangle}{h^{\mathrm{eff}}_n}\right]^2 \dd \ln f.
\end{equation}
Using a criterion that a minimum SNR of 8 is required for detection \cite{Allen:2005fk,Abbott:2016xvh}, in the bottom panel of Fig. \ref{fig:gw_detect_strain} we plot the maximum luminosity distance $D_L$ and redshift at which different detectors will be able to detect signals from the different A cases vs the mass of the central black hole. The distances for the example spectra (a)-(d) are chosen to lie at the detection horizon for that mass for an SNR of 8, giving: (a) $13 \mathrm{Mpc}$ with CE, (b) $79 \mathrm{Mpc}$ with CE, (c) $\sim 9 \mathrm{Gpc}$ with DECIGO, and (d) $1.2 \mathrm{Gpc}$ with LISA. 

While LIGO A+ has a detection horizon for these sources of only $\sim 1 \mathrm{Mpc}$ and thus can only detect sources within the Local Group, one can see that, even with the reduced amplitude associated with the less-compact disks, future ground-based detectors like Cosmic Explorer and the Einstein Telescope will be able to detect systems with stellar-origin black holes of $\sim 10 - 100 M_{\odot}$ out to $\sim 50 \mathrm{Mpc}$, within the range of the Virgo supercluster of galaxies \cite{Kashibadze:2020uux}. For disks around supermassive black holes, LISA should be able to detect their signals out to $\sim 1 \mathrm{Gpc}$, and the proposed DECIGO mission, due to its excellent sensitivity, should be able to detect disks around intermediate-mass black holes of $\sim 10^3 M_{\odot}$ out to cosmological distances of $\sim 9 \mathrm{Gpc}$, or redshift $z \sim 1$. We should note that these estimates correspond to a conservative lower limit of the detection horizon, as the quasi-monochromatic signals will persist for a long time beyond the end of our simulations. In \cite{Wessel:2020hvu} the subsequent decay in amplitude of the long-lived quasi-monochromatic signal was associated with the decrease in mass of the disk due to accretion onto the black hole. They obtained good agreement for a simple model of the late-time quasi-monochromatic signal of the form $h \sim B e^{(i\omega_0 - \gamma)t}$ where the decay rate constant $\gamma$ was obtained via a fit to the disk rest mass and the coefficient $B$ was obtained via a least-squares fit to the late-time part of the observed $l = m = 2$ gravitational wave signal. Including that extrapolated part of the signal, they found that this increased the detection horizon by up to $\sim 30\% - 50\%$. Such an extrapolation procedure is more difficult for our present simulations, as the saturation of the $m = 1$ PPI occurs later so we have less of the late-time waveform; hence, we do not attempt such a fit here. However, we expect that an increase in the detection horizon of $\sim 30\% - 50\%$ remains a reasonably optimistic estimate once the late-time signal is taken into account. A crucial question is whether the novel higher-frequency signature from the $m = 2$ PPI mode in massive disks can be distinguished from a signal from a less-massive disk. To investigate this we computed the mismatch between the signals from cases A1 and A3. The match function is defined as 
\begin{equation}
    \mathcal{M}_{\textup{GW}} = \max_{(\phi_c,t_c)}\frac{\langle h_1 \vert h_2(\phi_c,t_c)\rangle}{\sqrt{\langle h_1 \vert h_1 \rangle \langle h_2 \vert h_2 \rangle}}, \label{eq:match}
\end{equation}
for two waveforms $h_1,\;h_2$, where in \eqref{eq:match} the expression is maximized over all possible phase shifts $\phi_c$ and time shifts $t_c$ between $h_1$ and $h_2$. The mismatch is $1 - \mathcal{M}_{\textup{GW}}$. For two sources with black holes of mass $10^{3}M_{\odot}$ at $5 \mathrm{Gpc}$, observed with DECIGO, we obtain a large mismatch of $\sim 0.6$, indicating that the signature of a more massive disk can easily be distinguished, provided the overall SNR is sufficiently large. 

\subsection{Multimessenger signals: electromagnetic emission}

\label{sec:EMe}

As discussed in previous works \cite{Wessel:2020hvu,Tsokaros:2022bhd,Wessel:2023jng,Ruiz:2026ytb}, accretion in BH-disk systems will also produce significant electromagnetic (EM) emission, making them powerful multimessenger sources. The accretion of magnetic poloidal flux onto the spinning black hole can enable the Blandford–Znajek mechanism \cite{Blandford1977} to launch polar jets, powered by the rotational energy of the central black hole. In addition, viscous mechanisms will release gravitational binding energy from matter orbiting close to the innermost circular orbit (ISCO), powering thermal emission via a combination of bremsstrahlung, synchrotron, and inverse-Compton emission \cite{Abramowicz:2011xu}. 
While in the present work we do not include magnetic fields (so as to provide a cleaner numerical experiment), in \cite{Ruiz:2026ytb} it was shown that a similar self-gravitating disk with mass ratio $M_0/M_{\mathrm{BH}} = 0.259$, a large black hole spin $\chi = 0.97$ aligned with the disk axis, and a $\Gamma = 4/3$ equation of state, endowed with an initial poloidal magnetic field with magnetic-to-gas pressure ratio $\beta^{-1} = 0.01$ developed a cleanly collimated BZ jet \cite{Blandford1977} with luminosity $L_{\mathrm{EM}} \sim 10^{54} \mathrm{erg} \mathrm{s}^{-1}$, consistent with the expected scaling of $L_{\mathrm{EM}} \sim 10^{54} \chi^2_{0.9} M^2_{10^6 M_{\odot}} B^2_{10^{10} G} \mathrm{erg} \mathrm{s}^{-1}$, where the magnitude is consistent with the range of predicted universal values \cite{Shapiro:2017cny}.

With regard to emission powered by accretion, in general we can write the electromagnetic luminosity produced from the disk as proportional to the accretion rate \cite{Shapiro83} with
\begin{equation}
    L_{\mathrm{EM}} = \epsilon \dot{M}_{0} c^2,
\end{equation}
where $\dot{M}_0$ is the accretion rate and $\epsilon$ is an efficiency factor. Taking the accretion rates observed in our simulations and assuming an efficiency of $\epsilon = 1\%$, following \cite{Wessel:2020hvu}, we get the values presented in Table \ref{tab:accretion}, from $\sim 10^{46} \mathrm{erg}\;\mathrm{s}^{-1}$ for the near-massless ML case to $\sim 10^{52} \mathrm{erg}\;\mathrm{s}^{-1}$ for the A2 and A3 cases. 
\setlength{\tabcolsep}{4pt}
\begin{table}[h]           
\caption{Maximum rest-mass accretion rate and corresponding estimated peak accretion-powered EM luminosity for $\epsilon = 0.01$.}                
\begin{tabular}{c c c}
    \hline \hline 
    \rule{0pt}{10pt}
    Model & $\dot{M}^{\mathrm{max}}_0\;[M_{\odot}\mathrm{s}^{-1}]$ & $L^{\mathrm{estimated \;peak}}_{\mathrm{EM}}\;[\mathrm{erg}\;\mathrm{s}^{-1}]$ \\
    \hline
    \rule{0pt}{10pt}
    ML & $1.1\times 10^{-6}$ & $10^{46}$ \\
    \hline
    \rule{0pt}{10pt}
    A1 & 0.09 & $10^{51}$ \\
    A2 & 0.50 & $10^{52}$ \\
    A3 & 0.93 & $10^{52}$ \\
    \hline 
    \rule{0pt}{10pt}
    B1 & 0.003 & $10^{49}$ \\
    B2 & 0.004 & $10^{50}$ \\
    B3 & 0.007 & $10^{50}$ \\
    \hline
\end{tabular}
\label{tab:accretion}
\end{table}
One may note that the accretion rates in Fig. \ref{fig:M0dot} show significant variability with time. For the A2 and A3 cases the accretion rate peaks at the time of saturation of the $m = 1$ PPI, when the ``blob" overdensity is at its largest, then gradually decreases as the maximum density decreases as the disk relaxes to a more quasi-equilibrium configuration. However, for the A1 case in particular we see the development of a persistent periodic oscillation in both the maximum rest-mass density and the accretion rate with frequency $f \sim 0.7 P^{-1}_c$, which (if it persisted in the equivalent magnetized disk) would likely produce a corresponding oscillation in the EM luminosity. This is consistent with the radial epicycle frequency $\kappa/2\pi \sim 0.73 P^{-1}_c$ at the radius of maximum density obtained from $\kappa = \sqrt{4\Omega^2 + 2r\Omega d\Omega/dr} \approx \sqrt{2(2 - q)}\Omega$ for an angular velocity profile $\Omega \propto r^{-q}$ with $q = q_c = \sqrt{3} \sim 1.73$, which the disks approach on saturation of the $m = 1$ PPI mode (see Sec. \ref{sec:dynamics}). Recent GRMHD simulations of aligned spinning BHs with self-gravitating disks~\cite{Ruiz:2026ytb} show that while magnetic fields damp the PPI, they do not completely suppress it. Therefore, this density oscillation should survive in a magnetized disk, and the corresponding periodicity would be imprinted on both the GW signal and the EM luminosity.
 Such quasi-periodic oscillations (QPOs) in accretion flows have been proposed to explain some AGN light curves~\cite{Kluzniak:2001ar,Okuda:2007zq}. The physical period of the A1 oscillation corresponds to $\sim 1 \mathrm{hr}$ for a black hole mass of $10^{6} M_{\odot}$, consistent with the mass and observed periodicity for quasar RE J1034+396 \cite{Czerny:2016ajj,Gierlinski:2008yz}. While this does not imply that RE J1034+396 possesses such a self-gravitating accretion disk, it demonstrates the importance of studying the instabilities and dynamics of BH-disk systems for astronomical observers. 

\section{Discussion}
\label{sec:discussion}

The Papaloizou-Pringle instability (PPI) in massive self-gravitating disks has received a significant amount of attention in recent years, as such unstable massive disks have the potential to be significant multimessenger sources for future ground- and space-based observatories across a range of astrophysical length scales and in a variety of contexts, from tidal disruptions in black hole-neutron star mergers and the collapse of massive rapidly rotating stars to the formation of galaxies in the early universe, and even potentially the mysterious ``Little Red Dots". Yet there is a broad parameter space of possible PPI-unstable BH-disk systems that are allowed by Einstein's field equations, and it is unclear which, if any, may exist in the universe. 

In this work we conducted a series of numerical experiments to investigate the dependence of both the nonlinear dynamics and the gravitational wave observables on two parameters: the mass of the disk and the initial angular momentum profile, parameterized by $q$, where at $t=0$ the specific angular momentum obeys $l \propto r^{2-q}$. We constructed axisymmetric equilibrium initial data for disks around spinning black holes with dimensionless spin $\chi = 0.8$. We used a $\Gamma$-law equation of state, and chose the spin of the black hole to be aligned with the disk axis. The BH-disk systems were evolved in full general relativity and general relativistic hydrodynamics for $\sim 30 P_c$. The masses of the disks ranged from a nearly massless case to $\sim 60\%$ of the mass of the black hole, and we tested two different values of $q$: ``A" cases with $q = 1.99$, near the maximally unstable limit of $q = 2$, and ``B" cases with $q = 1.85$, closer to the stability threshold of $q = q_c \sim 1.73$. 

We found that both parameters, the disk mass and initial angular momentum profile, had a large effect on the dynamics and gravitational wave observables. While the disks for the A and B cases both had a similar range of disk mass and disk compactness, the growth rate of the dominant $m = 1$ PPI mode was dramatically suppressed in the $q = 1.85$ B cases, such that they developed no ``blob" overdensity by the end of our simulations and produced GWs with far smaller amplitudes. 

With regard to the disk mass, we find that increasing the mass of the disk (for a constant inner disk radius, polytropic constant, and rotation law) \textit{delays} the growth and saturation time of the $m = 1$ PPI mode, going from a saturation time of $\sim 10 P_c$ in the near-massless case to $\sim 20 P_c$ in the A3 case with a disk mass of $60 \%$ of the BH mass. Note that Shibata et al. (2021) \cite{Shibata:2021sau} reported that increasing the disk mass \textit{for the same disk outer radius $r_{\mathrm{out}}$} resulted in an \textit{increase} in both the growth rate and maximum amplitude of the $m = 1$ PPI mode. The difference in results is due to choosing different sequences of disks: along our sequences $r_{\mathrm{out}}$ increases with disk mass. An increase in disk width is associated with the slower growth of the global $m = 1$ PPI mode, and indeed \cite{Shibata:2021sau} found that, for the same disk mass, less compact disks, with larger $r_{\mathrm{out}}$, show slower $m = 1$ PPI growth. 

From examining the evolution of the specific angular momentum profile we saw how saturation occurs: the angular momentum profile around the radius of maximum density transitions from the initial profile, unstable to the PPI, to the marginally stable profile, $l \propto r^{2 - q_c}$ where $q_c \sim \sqrt{3}$. While the maximum \textit{relative} amplitude (ratio) of the $m = 1$ PPI mode, $C_1/C_0$, decreases from $\sim 0.1$ in the near-massless case to $\sim 0.01$ in the A3 case, the \textit{absolute value} of the nonaxisymmetric density mode increases, and is associated with an increase in the maximum amplitude of the corresponding gravitational wave signal. However, the maximum amplitude for the A2 case (disk mass $\sim 20\%$ of the BH mass) is similar to that of the A3 case, suggesting that disks with masses larger than $\sim 60\%$ of the BH mass may not necessarily produce larger amplitude GWs. Newtonian simulations indicate that the PPI can persist up to mass ratios of $M_{\mathrm{disk}}/M_{\mathrm{BH}} \sim 5$ \cite{Woodward1994}, however it is suppressed in the limit of extremely strong self-gravity (i.e. a vanishing central mass) \cite{Goodman1988,Christodoulou1993}, although other instabilities can develop. This indicates there may be an \textit{optimum} mass ratio which produces the largest amplitude gravitational waves for a given BH mass, $r_{\mathrm{in}}, q,$ and equation of state. 

Our most interesting finding is that an $m = 2$ ellipsoidal PPI mode can grow \textit{first}, and produce a distinctive \textit{higher-frequency signature} in the GW signal. Unlike the $m = 1$ PPI, the growth rate of the $m = 2$ mode does not appear to be suppressed by increasing the disk mass. This may be related to the fact that the corotation radius for the $m = 2$ mode is inside the radius of maximum density, while the corotation radius for the $m = 1$ lies further out, but more work is needed to understand the precise dynamics.

We scaled our GW results for a range of astrophysical black hole masses and disk formation scenarios, and examined the detection horizons that future ground and space-based GW observatories can explore. As the disks evolved here are less compact than those explored by, e.g., Wessel et al. (2020) \cite{Wessel:2020hvu}, the GW strain amplitudes and maximum observable distances are correspondingly somewhat smaller. Nonetheless, Cosmic Explorer and the Einstein Telescope should be able to detect signals from massive unstable disks like ours around $\sim 10 - 100 M_{\odot}$ BHs out to $\sim 50 \mathrm{Mpc}$, while LISA should be able to detect signals from disks around $\sim 10^5 M_{\odot}$ supermassive black holes out to $\sim 1 \mathrm{Gpc}$. As in previous studies \cite{Wessel:2020hvu,Tsokaros_2022a}, we found that the proposed DECIGO mission \cite{DECIGO} offers the best prospects for detection, reaching out to cosmological distances $\sim 9 \mathrm{Gpc},\;z \sim 1$ for $\sim 10^3 M_{\odot}$ black holes. Importantly, the large mismatch between the A3 and A1 signals, due to the high-frequency signature from the $m = 2$ PPI mode, suggests GW observatories should be able to use it to constrain properties of the disk across the entire observable range. 

Although we leave evolutions with magnetic fields and radiative transport to future work, we also considered the electromagnetic part of the multimessenger signal. From the BH accretion rate we estimate accretion powered luminosities of up to $\sim 10^{52} \mathrm{erg}\;\mathrm{s}^{-1}$ for a $1\%$ efficiency factor. If magnetized these disks could also launch Blandford-Znajek jets with luminosities up to $\sim 10^{54} \mathrm{erg}\;\mathrm{s}^{-1}$, as in \cite{Ruiz:2026ytb}. Furthermore, the quasi-periodic oscillations in the accretion rate we observe in one of our disks are consistent with the persistent quasi-periodic oscillations observed in some quasar light curves, providing further evidence that disk dynamical instabilities may be important for understanding both electromagnetic and GW observations of accreting black holes. 

In future work we intend to include the effect of a magnetic field and a black hole spin misaligned with the disk axis, consider significantly larger disk-to-BH mass ratios, and explore alternative fluid equations of state, testing whether the novel $m = 2$ PPI mode will still manifest. 

Movies and additional 3D visualizations highlighting
our simulations can be found at \cite{website}.

\vspace{2cm}

\begin{acknowledgments}
We thank members of the Illinois Relativity Undergraduate
Research Team (S. A. Dastgheib, Y. Guo, Y. Liang, C. Olson, O. Scanio, Z. Wang, O. Zhao) for assistance with some
of the visualizations. This research was supported, in part, by a grant from the Office of Undergraduate Research at the University of Illinois Urbana-Champaign. 
This work was supported in part by National Science Foundation (NSF) Grants PHY-2308242 and OAC-2310548 to the University of Illinois at Urbana-Champaign.
M. Ruiz also acknowledges support by the Project Cultivation Fund of Fuyao University Science and Technology 
under Grant Number PF2025-A18, the Generalitat Valenciana Grant
CIDEGENT/2021/046 and by the Spanish Agencia Estatal de Investigaci\'on (Grant PID2021-125485NB-C21).
This work used Anvil at Purdue University through allocation
MCA99S008, from the Advanced Cyberinfrastructure Coordination Ecosystem:
Services \& Support (ACCESS) program, which is supported by National Science Foundation Grants 2138259, 2138286, 2138307, 2137603, and 2138296. This research also used Frontera at TACC through allocation AST20025. Frontera is made possible by NSF award OAC-1818253.  The authors gratefully acknowledge the computer resources at MareNostrum and the technical support provided by the Barcelona Supercomputing Center (AECT-2023-1-0006).
\end{acknowledgments} 


\bibliographystyle{apsrev4-1}
\bibliography{references}


\appendix

\begin{figure*}[h] 
\begin{center}
\includegraphics[width=0.99\linewidth]{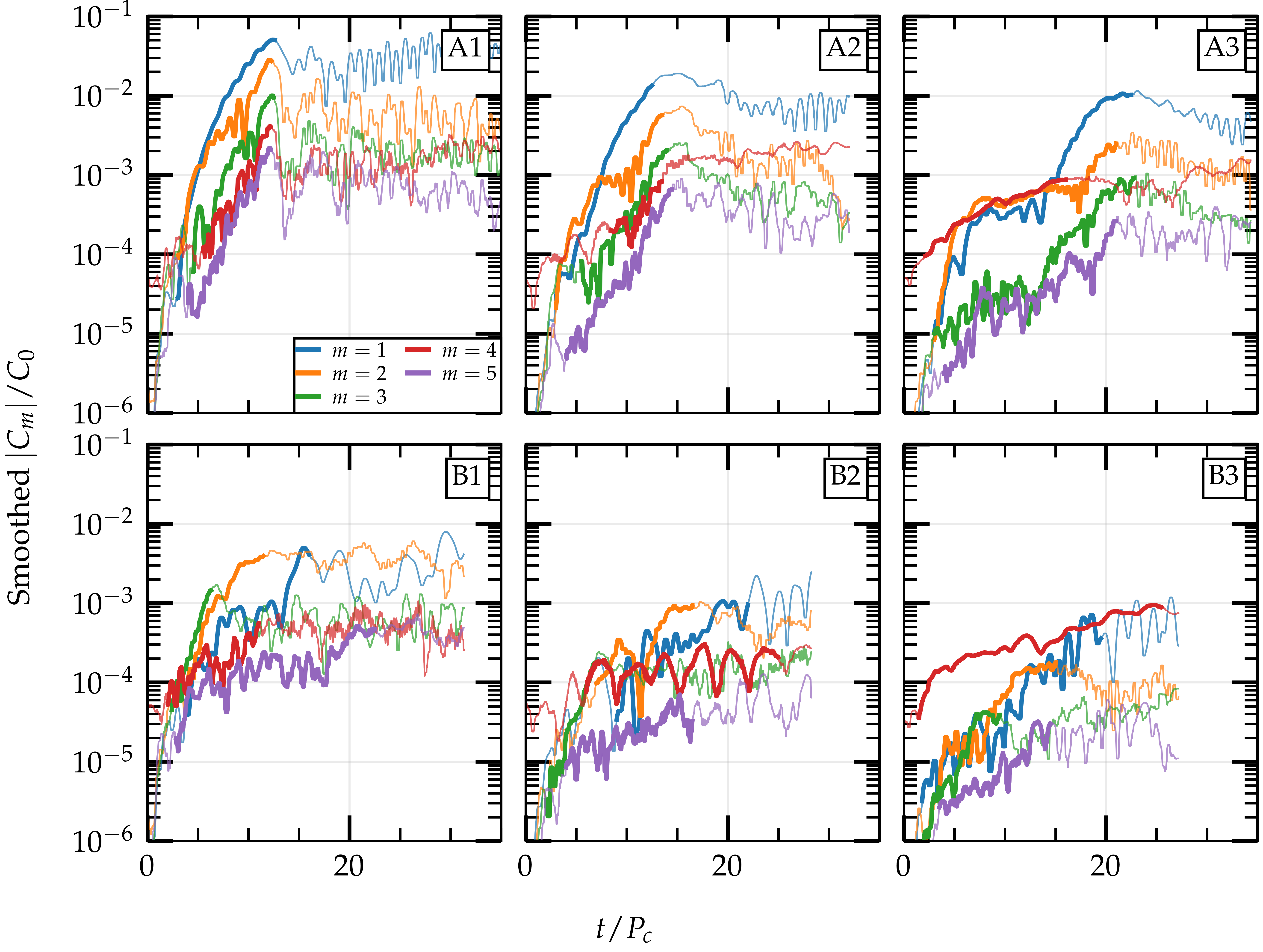}
\caption{$ \vert C_m \vert/C_0$ for $m = 1,2 \dots 5$, for all cases other than the near-massless ML case. The thick regions of each curve indicate the approximate growth regime before saturation. Here we have smoothed with a median filter with a window of $0.35P_c$.}
\label{fig:modes15_compare}
\end{center}
\end{figure*} 

\clearpage

\section{$C_m$ mode behavior}
\label{app:modes}

\begin{figure}[h] 
\begin{center}
\includegraphics[width=0.99\linewidth]{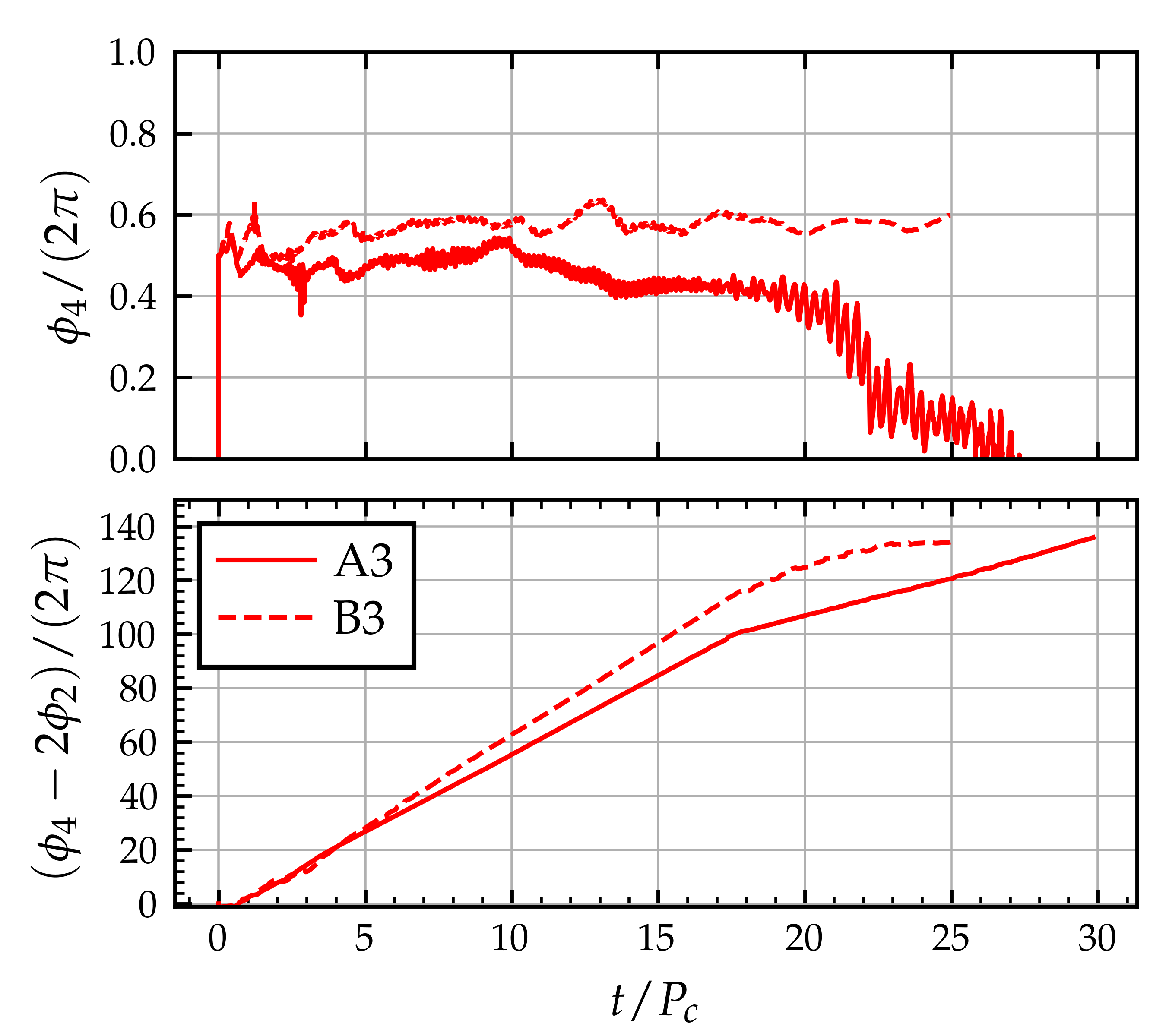}
\caption{Top: phase angle for the $m = 4$ density mode for the most massive cases, A3 and B3. Bottom: difference between the $m = 4$ phase angle, $\phi_4$, and two times the $m = 2$ phase angle, $\phi_2$.}
\label{fig:C4_phase}
\end{center}
\end{figure}

In Fig. \ref{fig:modes15_compare} we show the $C_m/C_0$ ratios of the azimuthal density modes for $m = 1$ to $5$ vs time for each case. One can see that in the early part of the evolution of the A2, A3, and B cases the $m = 2$ mode (orange) is leading the $m = 1$ mode (blue), with a slightly larger amplitude, indicating the regime in which the $m = 2$ PPI is dominant. The effective floor on the amplitude of the $m = 4$ mode is almost certainly an artifact of the Cartesian grid geometry, as discussed in \cite{Shibata:2021sau}. Evidence of that can be seen in Fig. \ref{fig:C4_phase}. In the top panel we show the phase angle for the $m = 4$ mode, $\phi_4$, as a function of time for the A3 and B3 cases. It is almost constant with time, unlike the angle for the $m = 1$ and $m = 2$ density modes, indicating that the $m = 4$ mode is fixed to the Cartesian grid. In the bottom panel we show the difference between $\phi_4$ and two times $\phi_2$. If the $m = 2$ mode were driven by the $m = 4$ grid artifact we would expect that difference to be constant with time. Instead we see it growing as the $m = 2$ mode rotates. This provides further evidence that the growth of the $m = 2$ density mode is physical. 

\begin{figure}[h] 
\begin{center}
\includegraphics[width=0.99\linewidth]{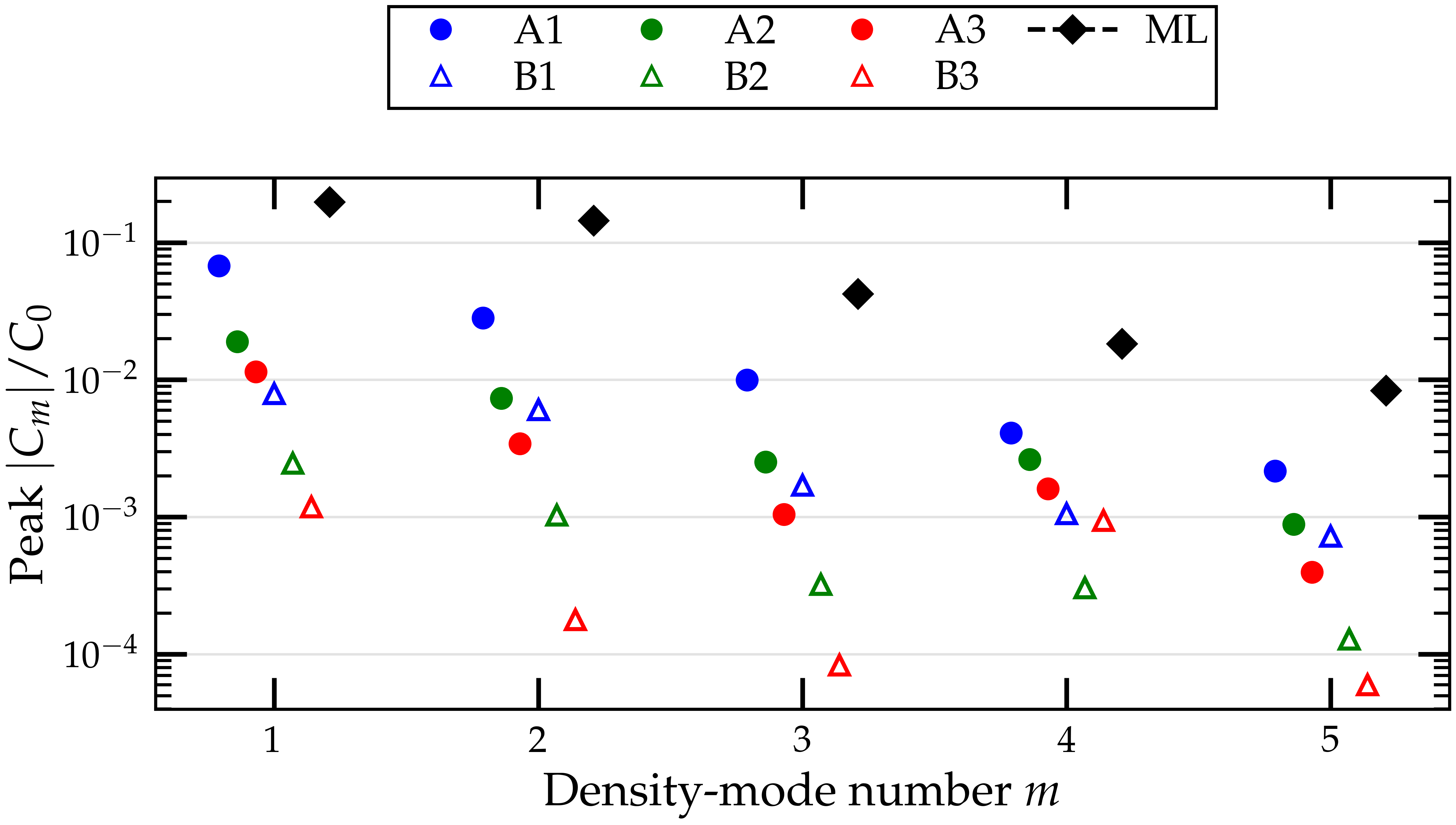}
\caption{Peak relative amplitudes for the $m = 1$ to $5$ density modes.}
\label{fig:modes15_amps}
\end{center}
\end{figure}

In Fig. \ref{fig:modes15_amps} we show the maximum relative amplitudes for the different modes for the ML case and the A and B cases. Here we see a fairly clear hierarchy, with the maximum amplitude decreasing roughly exponentially as $\mathrm{max}(C_m/C_0) \propto e^{-\kappa m}$ with mode number $m$. The relationship is cleanest in the ML and A1 cases. 

\section{$m = 2$ density eigenmode}
\label{app:m2_eigenmode}

\begin{figure}[H] 
\begin{center}
\includegraphics[width=0.99\linewidth]{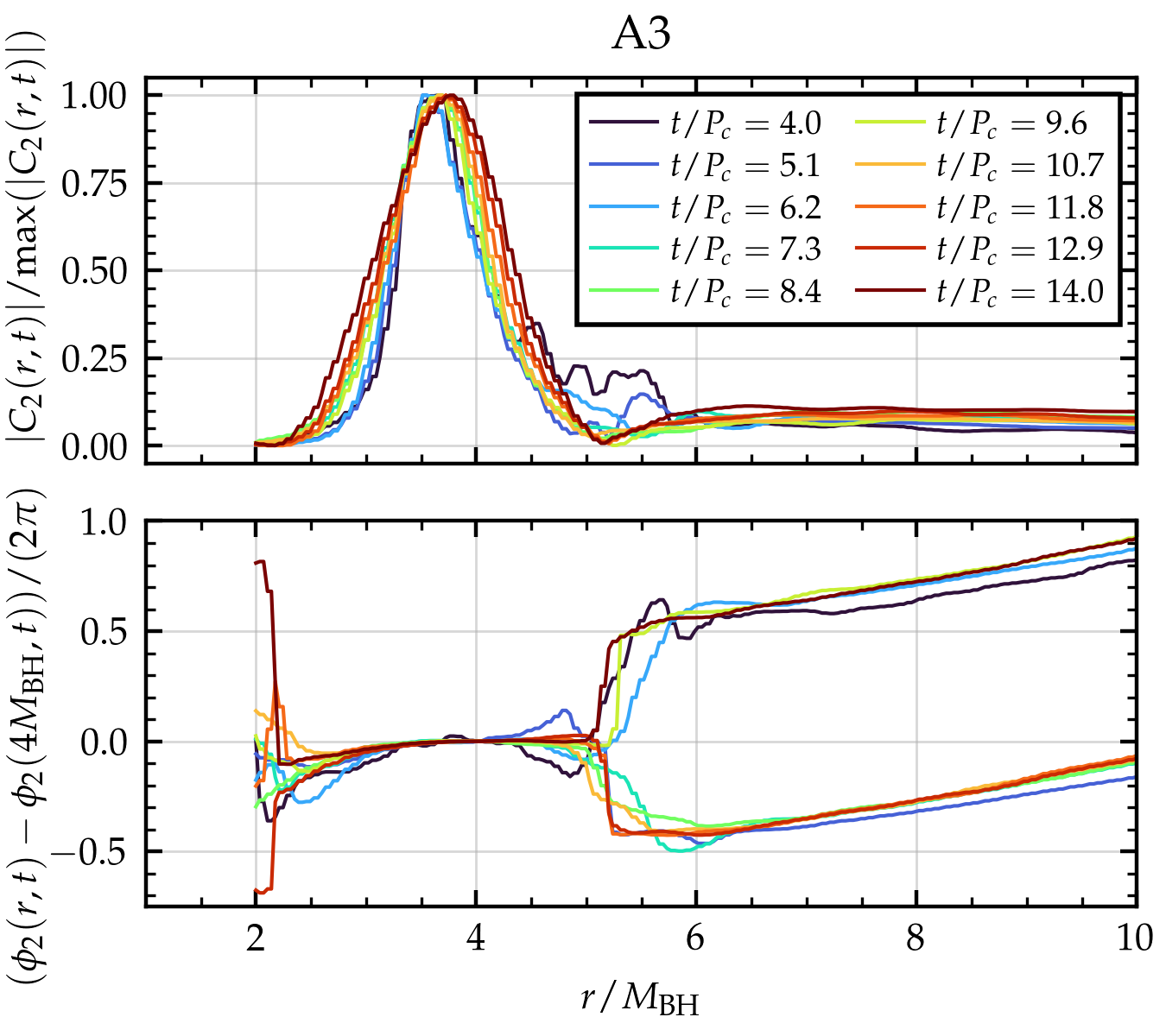}
\caption{Amplitude and phase of the $m = 2$ density mode, $C_2(r,t)$, for the A3 case as a function of radius. The different colored lines show the profiles for different times. In the top panel the amplitude profile is normalized by the maximum amplitude, and in the bottom panel the phase is aligned with respect to the phase at a reference radius, $r = 4 M_{\mathrm{BH}}$, to account for the rotation.}
\label{fig:c_2_mode}
\end{center}
\end{figure}

To confirm that the $m = 2$ density mode we observe is indeed a physical eigenmode of the system, we can examine the behavior of the amplitude and phase of $C_2(r,t)$. If it is an eigenmode, then the radial profile $\vert C_2(r,t) \vert$ should remain the same as the mode grows up to an overall scale factor, and the phase angle $\phi_2(r,t) := \mathrm{tan}^{-1}(\mathrm{Im}(C_2)/\mathrm{Re}(C_2))$ should remain the same up to an overall rotation. In Fig. \ref{fig:c_2_mode} we show the radial profiles of the amplitude and phase of the $m = 2$ density mode for the A3 case, at different times from $t/P_c = 4$ when the mode has grown sufficiently large, to $t/P_c = 14$ when the $m = 1$ density mode starts to dominate.

In the top panel we can see that the normalized amplitude profile does indeed remain consistent with time. In the bottom panel we can also see that the phase curves divide into two branches outside of the corotation radius at $r/M_{\mathrm{BH}} \sim 5$, however the two branches are spaced $2\pi$ apart and thus still represent one consistent rotating pattern. These results provide further evidence that the $m = 2$ PPI mode is physical.

\begin{figure}[H] 
\begin{center}
\includegraphics[width=0.99\linewidth]{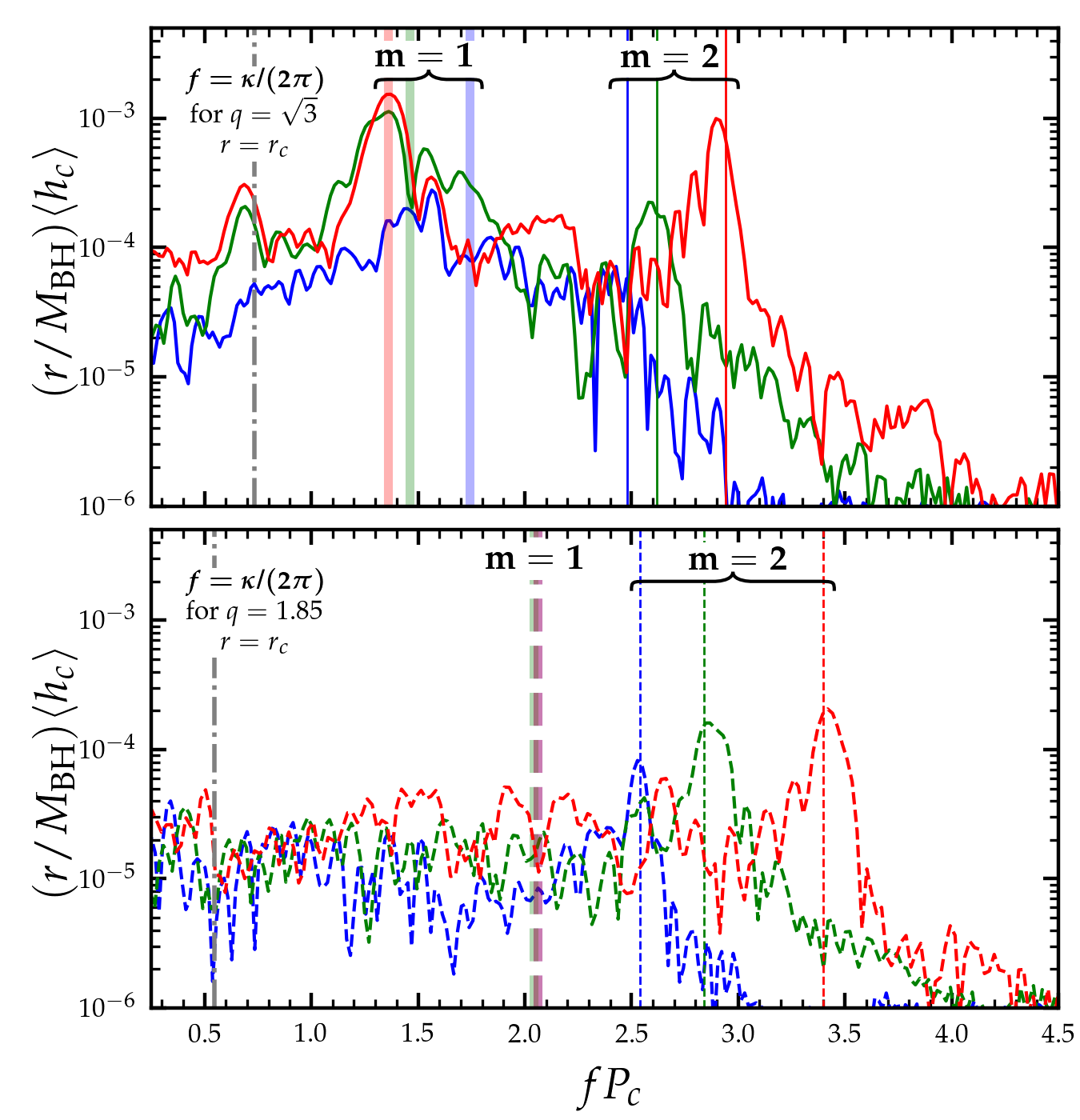}
\caption{Polarization- and sky-averaged characteristic strain in frequency space for the A cases (top) and B cases (bottom). The thick faded vertical lines show $2\pi f = 2 \Omega_{p,1}$ and the thin vertical lines show $2\pi f = 2 \Omega_{p,2}$. The dot-dashed vertical lines show the radial epicycle frequencies $f = \kappa/(2\pi)$ at the radius of maximum density for $q = \sqrt{3}$ and $q = 1.85$ for the A and B cases, respectively. For the B cases, here we compute $\Omega_{p,2}$ in the second regime from $t/P_c \sim 10$ to $20$ in Fig. \ref{fig:phase}, as it is that regime where the GWs are produced. The colors and line styles used for each case are the same as in Fig. \ref{fig:modes} and all other plots.}
\label{fig:frequency_spectra}
\end{center}
\end{figure} 

\section{GW spectra}
\label{sec:GW_spectra}

In Fig. \ref{fig:frequency_spectra} we show the normalized characteristic strain for the GW signals from the A (top) and B (bottom) cases in dimensionless units. The thick vertical lines show $f = 2\Omega_{p,1}/(2\pi)$, the expected GW frequency from a blob rotating at the $m = 1$ pattern speed $\Omega_{p,1}$, and the thin vertical lines show the same for the $m = 2$ density mode. The dot-dashed vertical lines show the radial epicycle frequency $f = \kappa/(2\pi)$ at the radius of maximum density, using $q = q_c = \sqrt{3}$ for the A cases where the $m = 1$ PPI saturates and $q = 1.85$ for the B cases where it does not. As noted in Sec. \ref{sec:dynamics} there is a change in the $m = 2$ pattern speed at around $t/P_c \sim 10$. Here, for the B cases, we use the $\Omega_{p,2}$ value for the second regime, after $t/P_c \sim 10$, as it is that regime in which most of the GWs are produced. As one might expect, there is good agreement between the observed dominant GW frequencies and the mode frequencies. The A2 and A3 cases show three clear peaks corresponding to signals from the $m = 2$ and $m = 1$ modes as well as the radial epicycle frequency. The A1 spectrum is less sharply peaked, but still consistent with the measured pattern frequencies. For the B cases one can see that the dominant frequency corresponds to that of the $m = 2$ PPI mode, although there is a small peak in the spectrum of the B3 case at the epicycle frequency for $q = 1.85$. 

\section{Trends with mass ratio}
\label{sec:trends}

\begin{figure}[H] 
\begin{center}
\includegraphics[width=0.99\linewidth]{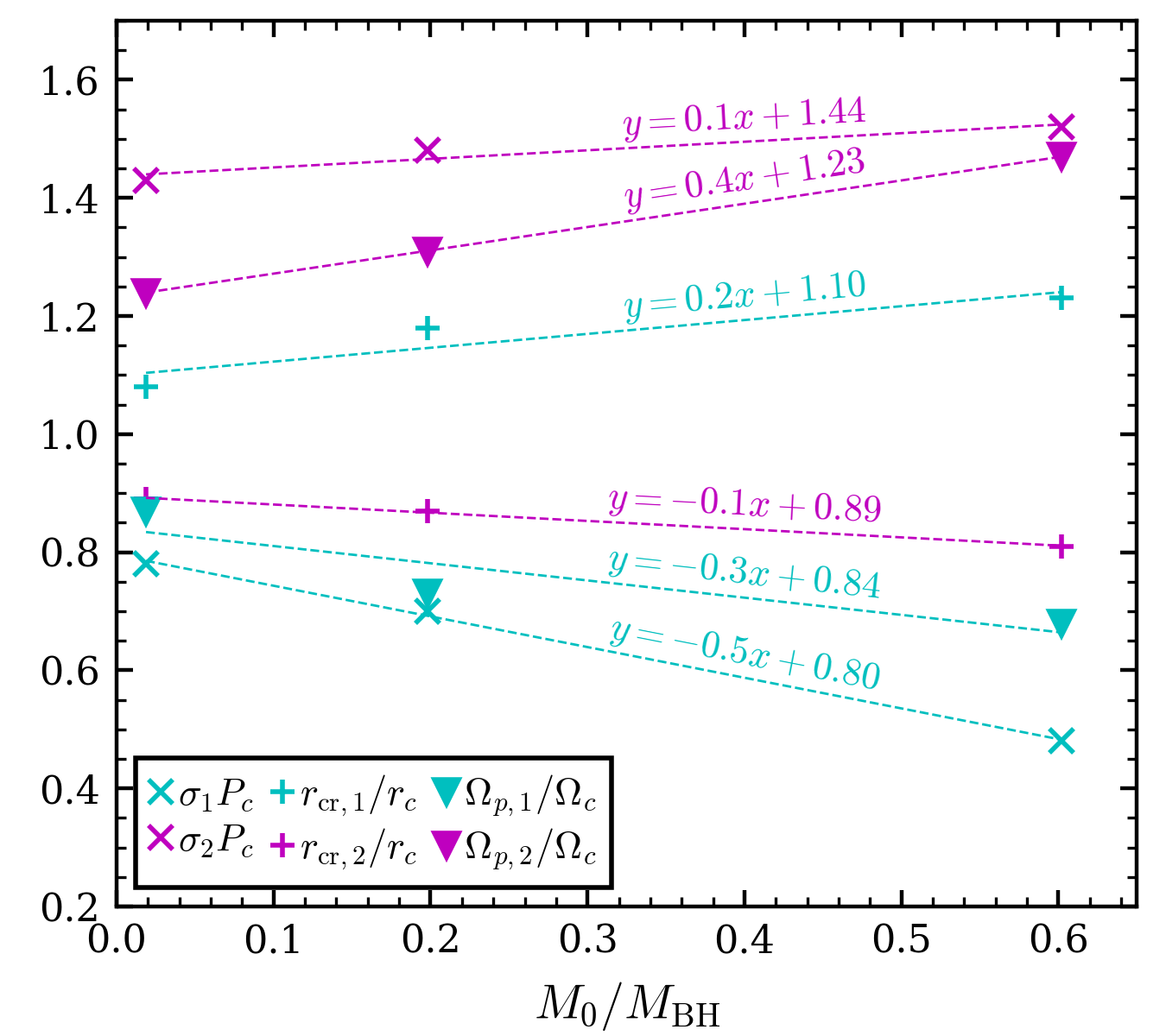}
\caption{Linear trendlines fitted to the data in Table \ref{tab:mode_data} for the A cases with respect to the disk-to-BH mass ratio.}
\label{fig:trends}
\end{center}
\end{figure}

In Fig. \ref{fig:trends} we show linear fits of the relationship between the disk-to-BH mass ratio, $M_0/M_{\mathrm{BH}}$, and the properties of the $m = 1$ and $m = 2$ density modes for the A sequence of disks with $q = 1.99$. One can see that the $m = 1$ mode (cyan) shows the opposite behavior with increasing $M_0/M_{\mathrm{BH}}$ compared to the $m=2$ (magenta). 

\end{document}